\documentclass[11pt,a4paper]{article}
\usepackage[T1]{fontenc}
\usepackage[utf8]{inputenc}
\usepackage{lmodern}
\usepackage{amsmath,amssymb,amsthm}
\usepackage[margin=25mm]{geometry}
\usepackage{booktabs,longtable,array,tabularx}
\usepackage{graphicx}
\usepackage{placeins}
\usepackage{ragged2e}
\usepackage{enumitem}
\usepackage{microtype}
\usepackage[numbers,sort&compress]{natbib}
\usepackage{xcolor}
\usepackage{hyperref}
\hypersetup{colorlinks=true,linkcolor=blue,citecolor=blue,urlcolor=blue,
 pdftitle={What is a robust stochastic volatility model? Measure changes, martingality and a common pricing method},
 pdfauthor={Artur Sepp and Parviz Rakhmonov}}
\newtheorem{proposition}{Proposition}[section]

\newtheorem{corollary}[proposition]{Corollary}
\theoremstyle{definition}
\newtheorem{definition}[proposition]{Definition}

\theoremstyle{remark}
\newtheorem*{remark}{Remark}
\newcommand{\E}{\mathbb{E}}
\newcommand{\PP}{\mathbb{P}}
\newcommand{\QS}{Q^{S}}
\newcommand{\RR}{\mathbb{R}}
\newcommand{\dd}{\,\mathrm{d}}
\newcommand{\ind}{\mathbf{1}}
\DeclareMathOperator{\Var}{Var}

\newcolumntype{P}[1]{>{\RaggedRight\arraybackslash}p{#1}}

\setlist{itemsep=3pt,topsep=5pt}
\newcommand{\panelSurfaces}{38}
\newcommand{\panelQuotesRaw}{3,222}
\newcommand{\panelQuotesKept}{2,650}
\newcommand{\panelFits}{266}

\newcommand{\panelFitsNew}{266}
\newcommand{\logsvFirstAll}{15}

\newcommand{\gaussFirstAll}{16}

\newcommand{\logsvFirstSix}{24}

\newcommand{\expouFirstSix}{5}
\newcommand{\logsvBelowHeston}{36}
\newcommand{\logsvBelowGauss}{22}
\newcommand{\logsvMeanA}{0.594}
\newcommand{\gaussMeanA}{0.615}

\newcommand{\logsvInterior}{38}
\newcommand{\hestonFellerBinds}{36}
\newcommand{\linearMomentBinds}{36}
\newcommand{\garchMomentBinds}{36}
\newcommand{\threeHalvesShapeBinds}{32}

\newcommand{\gaussNegMin}{28}
\newcommand{\gaussNegMax}{49}

\newcommand{\posSkewSurfaces}{11}
\newcommand{\posSkewExpou}{1.34}

\newcommand{\posSkewGarch}{1.53}
\newcommand{\posSkewBest}{0.63}
\newcommand{\posSkewLogsvFirstSix}{5}
\newcommand{\btcLossCount}{7}

\newcommand{\otherLossMax}{0.061}
\newcommand{\btcPositiveSurfaces}{5}
\newcommand{\loadingRatioMedian}{2.79}
\newcommand{\loadingRatioMin}{0.97}
\newcommand{\loadingRatioMax}{4.75}
\newcommand{\betaSignAgree}{22}
\newcommand{\logsvMarginMin}{3.93}

\newcommand{\referenceGapMax}{10.87}

\newcommand{\tltLevelRms}{2.8}
\newcommand{\tltLevelHistorical}{15.1}

\newcommand{\btcPositiveHestonBelow}{2}

\newcommand{\gldMonths}{129}
\newcommand{\gldPositive}{54}

\newcommand{\gldPositiveTwentyThree}{8}
\newcommand{\gldPositiveTwentyFour}{8}
\newcommand{\gldPositiveTwentyFive}{7}

\newcommand{\unrestrictedFits}{38}

\newcommand{\unrestrictedShortHalfLife}{19}
\newcommand{\unrestrictedMeanA}{0.426}
\newcommand{\gldGapThree}{0.06}

\newcommand{\spxFellerShare}{60}
\newcommand{\histFits}{266}
\newcommand{\histIndexBinds}{163}
\newcommand{\garchHistMomentBinds}{19}
\newcommand{\fellerCostMax}{1.220}
\newcommand{\fellerCostMedian}{0.301}
\newcommand{\logsvBelowHestonFree}{20}
\newcommand{\hestonFreeFellerViolations}{36}
\newcommand{\hestonFreeMeanA}{0.563}
\title{What is a robust stochastic volatility model?\\
 \large Measure changes, martingality and a common pricing method}
\author{Artur Sepp\textsuperscript{1,$*$} \quad and \quad Parviz Rakhmonov\textsuperscript{2}\\[6pt]
 {\small \textsuperscript{1}LGT Bank (Schweiz) AG, Z\"urich, Switzerland}\\
 {\small \textsuperscript{2}Marex, London, United Kingdom}}
\date{}

\begin{document}
\maketitle
{\let\thefootnote\relax\footnotetext{\textsuperscript{$*$}Corresponding author: Artur Sepp.\\
E-mail addresses: \href{mailto:artursepp@gmail.com}{artursepp@gmail.com} (A.~Sepp), \href{mailto:parviz.msu@gmail.com}{parviz.msu@gmail.com} (P.~Rakhmonov).
The views expressed in this paper are those of the authors and not necessarily those of their employers.}}

\begin{abstract}

A stochastic-volatility model that is estimated under the physical measure must support the changes of measure for valuation of derivative securities under pricing measures. The standard price of volatility risk is proportional to volatility, so the Girsanov kernel is unbounded and the martingale property of the asset price can differ between pricing measures. We classify kernels as proportional, deterministic and inverse, and we reduce the closure of a polynomial drift family to one exponent for each type. We call a specification robust when its drift family is closed with valid densities and its asset price is a true martingale under each pricing measure, also when the return--volatility dependence is positive. We also require a positive volatility state and a stationary variance with a finite second moment under the pricing measure. Among seven one-factor specifications of stochastic volatility, only lognormal volatility with the quadratic drift $A+B\sigma-C\sigma^2$ and return loading $\beta$ is closed under all three kernel types. Its asset price is a true martingale under a pricing measure if and only if $C\geq\beta$, and only the proportional part of a kernel moves $C$. We develop a spectral semi-analytic method that prices European options in all seven specifications. We calibrate the seven specifications under the robustness conditions on \panelSurfaces{} option surfaces of four asset classes. Among the six specifications with a positive volatility state, quadratic-drift lognormal volatility has the lowest root-mean-square implied-volatility error on \logsvFirstSix{} surfaces. The choice among one-factor specifications can therefore rest on admissibility, because one method prices them all.

\end{abstract}

\section{Introduction}
\label{sec:introduction}

A stochastic-volatility model is used for more than fitting a single option surface. Its parameters may be estimated from historical observations, transferred to a pricing measure, and used for valuation of derivative securities with different settlement or numeraire conventions. The model must remain well defined throughout that application. This issue is particularly visible when the return--volatility dependence is positive, or changes sign across market regimes.

For gold, the historical slope of volatility index changes on returns and the 25-delta call-minus-put skews at four expiries are all positive in 69 of 129 months. The corresponding counts are 26 of 127 for long-term US Treasuries and zero of 111 for the S\&P~500 (Section~\ref{sec:empirical-beta}). \citet{GuptaPascale2025} track the share of stocks with positive skews, and \citet{LiuPackhamSepp2025} document skew reversals in severe bear markets. A model should accommodate both signs of return--volatility dependence.

Our answer to the title question is operational. A robust model lets one parametric family, with explicit maps between its coefficients, serve the physical estimate, the pricing calibration and every numeraire-specific product of an application. No arbitrage argument imposes this closure. We require it because outside a closed family each measure has its own functional form, so that one pricer and one validation cannot cover the products of an asset class.
We call a stochastic-volatility model robust for an application when four properties hold on the horizons of that application (Definition~\ref{def:robust}). First, its drift family is closed under the measure and numeraire changes that the application uses, and every density in that chain is valid. Second, its discounted asset is a true martingale under each pricing measure, also when the return--volatility dependence is positive. Third, its volatility state is positive. Fourth, its variance has a stationary law with a finite second moment under the pricing measure of the money-market numeraire. Robustness in this sense is a property of one specification. It differs from model uncertainty, which \citet{Cont2006} measures over a set of pricing models that agree with the same market prices.

We apply the definition to seven well-known one-factor diffusion specifications of stochastic volatility in Section~\ref{sec:diffusions}, namely signed Gaussian volatility, exponential Ornstein--Uhlenbeck (OU) volatility, Heston variance, linear-drift lognormal volatility, the generalised autoregressive conditional heteroskedasticity (GARCH) diffusion, the 3/2 variance model and quadratic-drift lognormal volatility.

The first property of robustness reduces to an algebraic rule. For a volatility state with noise proportional to $\sigma^\gamma$, a Girsanov kernel proportional to volatility adds a drift term proportional to $\sigma^{\gamma+1}$, and a deterministic kernel adds one proportional to $\sigma^\gamma$. The stock numeraire and proportional risk prices produce proportional kernels, and constant risk prices and quanto adjustments produce deterministic kernels. A polynomial drift family is closed under all kernels of one type if and only if it contains the corresponding monomial (Propositions~\ref{prop:closure} and~\ref{prop:affine-closure}). A kernel inversely proportional to volatility, which an excess return independent of volatility requires, adds a term proportional to $\sigma^{\gamma-1}$. Lognormal volatility with quadratic drift is the only one of the seven specifications that is closed under all three kernel types. The transformed drift then enters the model-specific martingality test. The other three properties are checked separately for each specification (Table~\ref{tab:scorecard}), and Section~\ref{sec:practice} measures what they cost on option surfaces.

\citet{JarrowProtterSanMartin2022} prove that the strict-local-martingale property of an asset in a one-factor stochastic-volatility model is invariant under a change of measure whose Girsanov kernel is bounded. Their counterexample for an unbounded kernel is lognormal volatility with a quadratic drift and no mean reversion, in which a kernel proportional to volatility turns a strict local martingale into a true martingale. \citet{BonesiniJacquierMuguruza2025} study the change of measure in rough volatility with a stochastic risk premium, under nonpositive correlation and a bounded premium. \citet{MadanWang2022} argue that continuous models are too constrained to fit both measures, because an equivalent change of probability cannot change volatility. Our kernel results satisfy this constraint, because a kernel changes the drift of volatility and leaves its loadings unchanged. The calibrations of Section~\ref{sec:practice} do not impose it, and we report the ratio of fitted to historical loadings. For quadratic-drift lognormal volatility we classify the kernels that preserve the martingale property, including unbounded kernels and positive correlation (Corollary~\ref{cor:kernel-martingale}).

True martingality remains an active part of volatility-model research. Recent work on exponentially fading memory signatures and on Volterra models uses this issue as a starting point \citep{SotnikovViot2026,GuyonJeanninJourdain2026}. Our results concern one-factor Markov diffusions. Roughness in the sense of \citet{GatheralJaissonRosenbaum2018} describes local regularity and does not by itself determine the martingale or stationary properties of a model. For lognormal volatility, \citet{FukasawaGatheral2022} derive a short-maturity smile formula in the rough SABR model, which contains the SABR and rough Bergomi models. The exponent rule of Section~\ref{sec:framework} applies inside a Volterra kernel. For the Volterra form of quadratic-drift lognormal volatility, \citet{SeppRakhmonovRoughLogSV2026} obtain the coefficient map~\eqref{eq:pq-map} and show that \(C_Q\geq0\) gives a valid density and \(C_Q\geq\beta\) a true martingale, for fractional kernels and for finite sums of exponential kernels. The pricing method of Section~\ref{sec:method} needs a Markov volatility state and does not cover these models.

Lognormal stochastic volatility (LogSV) with quadratic drift and its pricing methods are based on existing research. We write quadratic LogSV and linear LogSV for the specifications with quadratic and with linear drift. \citet{CarrWillems2019} study its stationary distribution, martingality and polynomial approximation, and \citet{SeppRakhmonovLogSV} develop its measure changes and transform-pricing approximations. In the notation of Section~\ref{sec:quadratic}, the volatility drift is $A+B\sigma-C\sigma^2$ and $\beta$ is the loading of volatility on the Brownian motion that drives returns. This paper covers the boundaries that calibration boxes and risk-premium maps reach, including a vanishing constant coefficient $A$ or quadratic coefficient $C$, the equality $C=\beta$, the strict expectation defect for every horizon when $C<\beta$, and the two inequalities that separate validity of the physical-to-pricing density from stock martingality under the resulting measure.

A comparison across specifications also needs one valuation method. The Heston, signed Gaussian and 3/2 models have closed-form transforms, and the other four specifications do not. We price all seven with one method. The transform of the log return solves a linear equation in one volatility coordinate. We discretise the coordinate by Chebyshev collocation and integrate time exactly with a matrix exponential. We call the method semi-analytic in the sense of \citet{ItkinMuravey2022}, because the option price is one explicit Fourier integral and the transform under the integral solves a linear system. The transform equation and the collocation technique are established \citep{Lewis2000,Trefethen2000}. The nearest pricing methods replace the volatility state by a continuous-time Markov chain on a grid and compute prices from matrix exponentials of its generator \citep{Chourdakis2004,KirkbyNguyenCui2017,CuiKirkbyNguyen2018}. \citet{WangEtAl2026} use a discrete Fourier transform in the price coordinate to split such a chain into one variance block for each frequency, which is the structure of our method. \citet{BretonDeFrutos2010} price options under discrete-time GARCH processes with a spectral Fourier--Chebyshev interpolation. We collocate the continuous-time transform equation at Chebyshev points instead of building a chain, and we choose the end conditions of the interval for each coordinate (Section~\ref{sec:method}). \citet{MensahEtAl2026} calibrate the Heston model and two jump extensions with one procedure on the same S\&P~500 options. They find that the diffusive part gives most of the accuracy and that jumps add little. Our contribution is one validated implementation for seven specifications on identical contracts.

This paper makes three contributions.
\begin{enumerate}
\item \emph{Criteria and classification.} We classify Girsanov kernels as proportional, deterministic and inverse (Definition~\ref{def:kernels}), and we reduce the closure of a drift family to one exponent for each type (Propositions~\ref{prop:closure} and~\ref{prop:affine-closure}, Table~\ref{tab:kernel-closure}). Table~\ref{tab:scorecard} applies the four properties to seven one-factor specifications in one notation, and Table~\ref{tab:numeraires} lists the numeraire changes by asset class.
\item \emph{Martingality across pricing measures.} For quadratic-drift lognormal volatility, Proposition~\ref{prop:martingale} gives the finite-horizon martingale condition \(C\geq\beta\), including \(A=0\) and \(C=\beta\). Corollary~\ref{cor:pq} separates the validity of the physical-to-pricing density from the martingale property. Corollary~\ref{cor:kernel-martingale} shows that deterministic and inverse kernels preserve the martingale property, and that a proportional kernel preserves it if and only if it keeps \(C\geq\beta\). Proposition~\ref{prop:stationary} gives the invariant laws at the Gamma and inverse-Gamma boundaries.
\item \emph{A common pricing method and its evidence.} Section~\ref{sec:method} develops the spectral semi-analytic method. Its prices agree with independent references within \(\referenceGapMax\times10^{-4}\) volatility points (Table~\ref{tab:solver-accuracy}). Section~\ref{sec:practice} calibrates the seven specifications to \panelSurfaces{} option surfaces of the S\&P~500 index, gold, Treasury bonds and bitcoin under the conditions of Table~\ref{tab:scorecard}. Among the six specifications with a positive state, quadratic LogSV has the lowest root-mean-square implied-volatility error (RMSE) on \logsvFirstSix{} surfaces.
\end{enumerate}

Section~\ref{sec:framework} defines the framework and states the closure rules. Sections~\ref{sec:diffusions} and~\ref{sec:quadratic} compare the seven specifications and analyse quadratic-drift lognormal volatility. Section~\ref{sec:method} presents the pricing method, and Section~\ref{sec:observations} relates volatility indices to the latent volatility. Section~\ref{sec:practice} presents the evidence. Section~\ref{sec:selection} gives the selection guide, and Section~\ref{sec:conclusion} concludes. Appendix~\ref{app:notation} collects the notation shared across sections. Appendix~\ref{app:proof} supplies the boundary proof, and Appendix~\ref{app:method} the derivations of the spectral semi-analytic method. Appendix~\ref{app:filter} sets out the filter likelihood for the historical dynamics, and Appendix~\ref{app:mc} the conditional Monte Carlo for the seven specifications. The replication package\footnote{\url{https://github.com/ArturSepp/StochVolModels}, directory \path{papers/robust_volatility_models_2026/replication}. Reproducing the calibrations requires the corresponding local market data, including licensed Bloomberg, ThetaData and Tardis inputs.} carries the observation conventions, the source audit, the calibration records of the option panel and the scripts that generate the exhibits.

\section{Measures, state variables and robustness criteria}
\label{sec:framework}

\subsection{Distinct mathematical and practical properties}

Table~\ref{tab:notation} in Appendix~\ref{app:notation} collects the notation shared across sections. We use the following questions to assess a specification.
\begin{enumerate}
\item \emph{Family closure.} Does a specified change of measure preserve the chosen functional family, possibly with different parameters?
\item \emph{Measure validity.} Does the candidate density define an equivalent probability measure on the finite horizon of interest?
\item \emph{Asset martingality.} Is the discounted traded asset a true martingale under its pricing measure?
\item \emph{Volatility regularity.} Does volatility remain in the intended state space without explosion?
\item \emph{Stationarity and moments.} Under which measure does an invariant probability exist, and which moments are finite?
\item \emph{Implementation.} Can prices and calibrations be computed accurately and reliably?
\end{enumerate}
Whether the relevant observations support the model is a further question that depends on the application. Section~\ref{sec:observations} states what index histories can and cannot identify, and the selection guide of Section~\ref{sec:selection} pairs each application with the checks it needs.

Five of these six questions define the four properties of robustness in this paper. By an application we mean a finite horizon together with the measure and numeraire changes that are used on it.

\begin{definition}[Robust specification]
\label{def:robust}
A specification is robust for an application if it has the following four properties.
\begin{enumerate}
\item \emph{Closure.} The drift family is closed under every measure and numeraire change of the application, and every density is valid on the horizon (questions 1 and 2).
\item \emph{Martingality.} The discounted asset is a true martingale under each pricing measure of the application, on a parameter domain that includes positive return--volatility dependence (question 3).
\item \emph{Positivity.} The volatility state is positive (question 4).
\item \emph{Stationarity.} The variance has a stationary law with a finite second moment under the pricing measure \(Q\) of the money-market numeraire (question 5).
\end{enumerate}
\end{definition}

We state the fourth property under \(Q\), because the asset price can be a true martingale while volatility has no stationary law under the stock-numeraire measure (Section~\ref{sec:quadratic}). A positive state excludes a signed volatility coefficient and a variance that reaches zero. The second moment is the moment that a finite standard error of the long-run variance requires. Both conditions restrict parameters, and Section~\ref{sec:practice} measures what they cost in calibration.

These questions are not interchangeable. Family closure is a modelling convenience. The absence of arbitrage does not require it. Stationarity concerns long-run behaviour and is not necessary for a finite-horizon pricing measure. A strict local martingale can occur in an arbitrage-free model under an appropriate admissibility convention \citep{CoxHobson2005}, but it requires care when relating expectation prices, traded asset values and changes of numeraire. We focus on models in which the discounted underlying is a true martingale.

The martingale property is also not automatically shared by the pricing measures of an incomplete market. \citet{JarrowProtterSanMartin2022} show that, for an asset with a one-factor volatility, the strict-local-martingale property survives every change of the volatility drift by a bounded kernel, and that it can fail to survive an unbounded one. Corollary~\ref{cor:kernel-martingale} classifies the kernels of Definition~\ref{def:kernels} in this respect for quadratic-drift lognormal volatility.

Volatility may denote a positive state \(\sigma\), the square root of a nonnegative variance \(V\), or a signed coefficient multiplying the price Brownian motion. We identify the convention for each model. Choosing a volatility risk premium selects a pricing measure in an incomplete market and does not make that market complete.

\subsection{A consistent physical-to-pricing measure change}

Let \(S\) denote the asset price discounted by the money-market account, and initially suppose that its physical dynamics are
\begin{align}
 \frac{\dd S_t}{S_t}&=\alpha_t\dd t+\sigma_t\dd W_t^{(0),P},\label{eq:physical-price}\\
 \dd\sigma_t&=\mu_P(\sigma_t)\dd t+
 \nu_\sigma(\sigma_t)\bigl(\rho\dd W_t^{(0),P}
       +\sqrt{1-\rho^2}\dd W_t^{(1),P}\bigr),\label{eq:physical-vol}
\end{align}
where the two Brownian motions are independent and \(\rho\in[-1,1]\).
Consider the positive local martingale
\begin{equation}
 L_t=\mathcal E\left(
 -\int_0^t\lambda_0(u)\dd W_u^{(0),P}
 -\int_0^t\lambda_1(u)\dd W_u^{(1),P}\right).
 \label{eq:density}
\end{equation}
We assume that the integrands are progressively measurable and square integrable on every finite horizon, almost surely \citep[Section~3.5]{KaratzasShreve1991}. If \(\E^P[L_T]=1\), this density defines an equivalent measure on \(\mathcal F_T\), and
\begin{equation}
 \dd W_t^{(i),Q}=\dd W_t^{(i),P}+\lambda_i(t)\dd t.
 \label{eq:girsanov-shift}
\end{equation}
The transformed volatility drift is
\begin{equation}
 \mu_Q(t,\sigma_t)=\mu_P(\sigma_t)-
 \nu_\sigma(\sigma_t)\bigl(\rho\lambda_0(t)+\sqrt{1-\rho^2}\lambda_1(t)\bigr).
 \label{eq:generic-drift-change}
\end{equation}
General stochastic risk prices can introduce path dependence. A Markov drift is recovered only after an appropriate restriction on the risk prices.

Removing the discounted asset drift requires \(\alpha_t=\lambda_0(t)\sigma_t\). In particular, the commonly used specification \(\lambda_i(t)=\ell_i\sigma_t\), with constant \(\ell_i\), imposes
\begin{equation}
 \alpha_t=\ell_0\sigma_t^2.
 \label{eq:compatible-risk-premium}
\end{equation}
This assumption cannot be combined with an arbitrary prescribed physical excess drift, and removing the drift alone does not establish true martingality of \(S\) under \(Q\). In the Heston model this specification makes the equity premium and the variance risk premium proportional to variance. \citet{Heston1993} introduces the proportional variance risk premium, and \citet[Section~3.1]{HestonJacobsKim2026} list \citet{Bates2000}, \citet{Pan2002} and \citet{AitSahaliaKimmel2007} among the estimations that impose the proportional equity premium. Definition~\ref{def:kernels} places the specification among three kernel types.

\begin{definition}[Closure under a specified transformation]
A coefficient family is closed under a stated measure change if the transformed coefficients belong to the same family for the parameter values under consideration. Algebraic closure, preservation of the admissible parameter domain, and validity of the density are separate requirements.
\end{definition}

The drift corrections produced by proportional risk prices and by the stock numeraire are monomials in the volatility state, which makes closure of a finite monomial drift family a question about one exponent and whether the correction coefficients vanish. Until the stock-numeraire density is shown to have unit expectation, the stock-numeraire measure is only a candidate (Section~\ref{sec:stock-numeraire}). We call the drift that this density would produce the stock-numeraire candidate, or stock candidate.

\begin{proposition}[Closure of finite monomial drift families]
\label{prop:closure}
On the state interval \((0,\infty)\), let \(\mathcal{X}\) satisfy
\begin{equation}
 \dd \mathcal{X}_t=\mu(\mathcal{X}_t)\dd t+v\mathcal{X}_t^{\gamma}\bigl(\rho\dd W_t^{(0)}+\sqrt{1-\rho^2}\dd W_t^{(1)}\bigr),
 \qquad v>0,\quad \gamma\geq0,
 \label{eq:closure-state}
\end{equation}
and let the asset volatility be \(g(\mathcal{X})\) with \(g(x)=x\) when \(\mathcal{X}\) is a volatility and \(g(x)=\sqrt{x}\) when \(\mathcal{X}\) is a variance. Consider the family \(\mu(x)=\sum_{j}a_jx^{p_j}\) with a finite set of distinct real exponents \(\{p_j\}\) and unrestricted real coefficients \(a_j\). Define
\begin{equation}
 r=\begin{cases}\gamma+1,&g(x)=x,\\\gamma+\tfrac12,&g(x)=\sqrt{x},\end{cases}
 \qquad d_S=\rho v,\qquad
 d_{PQ}=-v\bigl(\rho\ell_0+\sqrt{1-\rho^2}\,\ell_1\bigr).
 \label{eq:correction-exponent}
\end{equation}
The stock-numeraire candidate adds \(d_Sx^r\) to the drift, and the proportional risk prices \(\lambda_i=\ell_ig(\mathcal{X})\) add \(d_{PQ}x^r\). Both transformations map the coefficient family onto itself if and only if
\begin{equation}
 r\in\{p_j\}\quad\text{or}\quad d_S=d_{PQ}=0.
 \label{eq:closure-condition}
\end{equation}
When \(r\in\{p_j\}\), only that monomial's coefficient changes. When both corrections vanish, both transformations are the identity. Condition~\eqref{eq:closure-condition} is algebraic closure of the unrestricted coefficient family. Preservation of an admissible parameter domain is a separate requirement.
\end{proposition}

\begin{proof}
Under the stock candidate, \(\dd W_t^{(0),S}=\dd W_t^{(0)}-g(\mathcal{X}_t)\dd t\), so the drift of \(\mathcal{X}\) gains \(v\mathcal{X}^{\gamma}\rho\,g(\mathcal{X})\). Under the physical-to-pricing density, \(\dd W_t^{(i),P}=\dd W_t^{(i),Q}-\lambda_i(t)\dd t\), so the drift gains \(-v\mathcal{X}^{\gamma}(\rho\lambda_0+\sqrt{1-\rho^2}\lambda_1)=-v(\rho\ell_0+\sqrt{1-\rho^2}\,\ell_1)\mathcal{X}^{\gamma}g(\mathcal{X})\). A zero correction preserves every coefficient family. For a nonzero correction, linear independence of distinct real monomials on \((0,\infty)\) implies that \(dx^r\) lies in the span of \(\{x^{p_j}\}\) exactly when \(r\) is one of the \(p_j\). A coefficient translation is then bijective on the unrestricted family. Applying this argument to each correction gives~\eqref{eq:closure-condition}.
\end{proof}

The same algebra applies to signed volatility on \(\RR\) when all powers involved are nonnegative integers, as in signed Gaussian volatility (\(\gamma=0\), exponent one). For the following failure-of-closure statements, the correction under consideration is assumed nonzero. Heston variance (\(\gamma=\tfrac12\), exponent one, linear drift) and the 3/2 variance model (\(\gamma=\tfrac32\), exponent two, drift \(aV-cV^2\)) are closed, and the GARCH diffusion (\(\gamma=1\), exponent \(\tfrac32\), linear drift) is not. Lognormal volatility (\(\gamma=1\), exponent two) is closed with a quadratic drift and not with a linear one, and the exponential-OU drift \(\sigma(\kappa m+\nu^2/2-\kappa\log\sigma)\) is not polynomial, so the added \(\sigma^2\) term leaves its family. For a volatility state with \(\gamma=1\) we also write the noise with independent loadings as \(\sigma(\beta\dd W^{(0)}+\varepsilon\dd W^{(1)})\), where
\begin{equation}
 \beta=\rho v,\qquad \varepsilon=v\sqrt{1-\rho^2},\qquad v^2=\beta^2+\varepsilon^2.
 \label{eq:loading-bridge}
\end{equation}
The loading \(\beta\) on the Brownian motion that drives returns is the volatility beta, and the stock correction is \(\beta\sigma^2\). The rule decides closure only. Validity of the density, true martingality and the sign of the corrected leading coefficient are separate questions, answered model by model in Section~\ref{sec:diffusions}.

\subsection{The stock numeraire and the auxiliary diffusion}
\label{sec:stock-numeraire}

Under \(Q\), let \(\dd S_t/S_t=\sigma_t\dd W_t^{(0),Q}\) with \(S_0>0\). If \(S/S_0\) is a true martingale, the stock-numeraire measure is defined by
\begin{equation}
 \left.\frac{\dd\QS}{\dd Q}\right|_{\mathcal F_T}=\frac{S_T}{S_0}.
 \label{eq:stock-density}
\end{equation}
The volatility drift then acquires the correction
\begin{equation}
 \mu_S(\sigma)=\mu_Q(\sigma)+\rho\sigma\nu_\sigma(\sigma).
 \label{eq:stock-correction}
\end{equation}
To establish martingality, one first applies this calculation to stopped, bounded densities and studies the resulting auxiliary process. It would be circular to assume the global measure~\eqref{eq:stock-density} in a proof of its own existence. The connection between stochastic exponentials and auxiliary-process boundary behaviour is developed, for example, by \citet{Sin1998} and \citet{MijatovicUrusov2012}. Every measure-equivalence statement here concerns a fixed finite horizon.

\subsection{Closure under asset-class numeraires}
\label{sec:numeraires}

The stock numeraire of Section~\ref{sec:stock-numeraire} is one member of a family. Every measure change in this paper has a density of stochastic-exponential form in the two Brownian motions, and the volatility drift gains the Girsanov kernel multiplied by the volatility loadings. Proposition~\ref{prop:closure} covers kernels proportional to the asset volatility. Applications also produce kernels with a deterministic part. A constant market price of risk, a quanto adjustment with deterministic exchange-rate volatility and a forward measure under Gaussian interest rates shift the Brownian motions by deterministic functions. We therefore extend the closure rule to kernels that are affine in the asset volatility.

The mechanism is the same in every asset class. A numeraire that is the asset itself, or a derivative security whose value moves one for one with it, has the asset volatility as its own volatility. Measuring prices in units of that numeraire therefore shifts the return Brownian motion by \(\sigma_t\dd t\), and the volatility state inherits the shift through its loading on the return noise. When the drift family does not contain the shifted drift, a pricer built for the original family does not apply under the new numeraire.

\begin{definition}[Girsanov kernels and their types]
\label{def:kernels}
A Girsanov kernel is a pair \(\varphi=(\varphi_0,\varphi_1)\) of progressively measurable processes that are square integrable on \([0,T]\), almost surely. The pair is listed in the order of the Brownian motions \((W^{(0)},W^{(1)})\). Its density is \(\mathcal E\bigl(\int_0^\cdot\varphi_0\dd W^{(0)}+\int_0^\cdot\varphi_1\dd W^{(1)}\bigr)_T\), and the kernel is valid on the horizon \(T\) if this density has unit expectation. A valid kernel defines a measure \(Q^N\) under which \(\dd W_t^{(i)}=\dd W_t^{(i),N}+\varphi_i(t)\dd t\). The risk prices of~\eqref{eq:density} are the kernel \(\varphi_i=-\lambda_i\). Let \(g(\mathcal{X})\) be the asset volatility of Proposition~\ref{prop:closure}, and let \(h_i\), \(c_i\) and \(k_i\) be bounded deterministic functions. We call a kernel
\begin{enumerate}
\item \emph{proportional} if \(\varphi_i(t)=h_i(t)\,g(\mathcal{X}_t)\),
\item \emph{deterministic} if \(\varphi_i(t)=c_i(t)\),
\item \emph{inverse} if \(\varphi_i(t)=k_i(t)/g(\mathcal{X}_t)\).
\end{enumerate}
An \emph{affine} kernel is the sum of a deterministic and a proportional kernel.
\end{definition}

In the terminology of affine term-structure models, a proportional kernel gives the completely affine market price of risk of \citet{DaiSingleton2000}, and an inverse kernel gives the intercept term of the extended affine specification of \citet{CheriditoFilipovicKimmel2007}.

The two components of a kernel have separate readings when the kernel takes the physical measure to the pricing measure. The component \(\varphi_0\) prices the return shock. It fixes the physical excess drift of the asset, \(\alpha_t=-\varphi_0(t)\sigma_t\), because the pricing measure removes the drift in~\eqref{eq:physical-price}. A proportional kernel therefore gives an excess drift proportional to variance, a deterministic kernel gives a Sharpe ratio that does not depend on volatility, and an inverse kernel gives an excess drift that does not depend on volatility. The component \(\varphi_1\) prices the volatility shock that is orthogonal to returns. Both components enter the volatility risk premium, which is the drift change in~\eqref{eq:generic-drift-change}. For the Heston model, \citet{HestonJacobsKim2026} show that the proportional kernel is equivalent to an exponential-affine pricing kernel with two preference parameters. The first is an aversion to index risk and the second is an aversion to variance risk. They also show that risk premia with intercepts, which need an inverse kernel, can give pricing kernels that are not monotone in variance. The remark after Proposition~\ref{prop:affine-closure} records what an inverse kernel adds to the closure rule.

\begin{definition}[Noise and correction exponents]
\label{def:correction-exponents}
Let the state \(\mathcal{X}\) have the noise \(v\mathcal{X}^{\gamma}\) of~\eqref{eq:closure-state} and the asset volatility \(g(\mathcal{X})\) of Proposition~\ref{prop:closure}. We call \(\gamma\) the noise exponent. A kernel of Definition~\ref{def:kernels} changes the drift of \(\mathcal{X}\) by the noise coefficient \(vx^{\gamma}\) times \(\rho\varphi_0+\sqrt{1-\rho^2}\,\varphi_1\). The correction is therefore proportional to \(x^{\gamma}g(x)=x^{r}\) for a proportional kernel, to \(x^{\gamma}\) for a deterministic kernel and to \(x^{\gamma}/g(x)=x^{2\gamma-r}\) for an inverse kernel, with \(r\) from~\eqref{eq:correction-exponent}. We call \((r,\gamma,2\gamma-r)\) the correction exponents of the three kernel types.
\end{definition}

\begin{proposition}[Closure under affine Girsanov kernels]
\label{prop:affine-closure}
In the setting of Proposition~\ref{prop:closure}, let a measure \(Q^N\) be defined on \(\mathcal F_T\) by a density
\(\mathcal E\bigl(\int_0^\cdot\varphi_0\dd W^{(0)}+\int_0^\cdot\varphi_1\dd W^{(1)}\bigr)_T\) with unit expectation and kernels
\begin{equation}
 \varphi_i(t)=c_i(t)+h_i(t)\,g(\mathcal{X}_t),\qquad i=0,1,
 \label{eq:affine-kernel}
\end{equation}
where \(c_i\) and \(h_i\) are bounded deterministic functions. Under \(Q^N\) the drift of \(\mathcal{X}\) gains
\begin{equation}
 v\bigl(\rho c_0+\sqrt{1-\rho^2}\,c_1\bigr)x^{\gamma}
 +v\bigl(\rho h_0+\sqrt{1-\rho^2}\,h_1\bigr)x^{r},
 \label{eq:affine-correction}
\end{equation}
with \(r\) as in Proposition~\ref{prop:closure}. Allow the coefficients \(a_j\) to depend on time. The family \(\mu(x)=\sum_ja_jx^{p_j}\) is closed under every kernel of the form~\eqref{eq:affine-kernel} if and only if \(\{\gamma,r\}\subset\{p_j\}\). It is closed under every proportional kernel (\(c_0=c_1=0\)) if and only if \(r\in\{p_j\}\), and under every deterministic kernel (\(h_0=h_1=0\)) if and only if \(\gamma\in\{p_j\}\).
\end{proposition}

\begin{proof}
Girsanov's theorem gives \(\dd W_t^{(i)}=\dd W_t^{(i),N}+\varphi_i(t)\dd t\). Substitution into the noise term \(v\mathcal{X}^{\gamma}(\rho\dd W^{(0)}+\sqrt{1-\rho^2}\dd W^{(1)})\) yields~\eqref{eq:affine-correction}, so the two added terms are monomials of exponents \(\gamma\) and \(r\) with deterministic coefficients. Sufficiency follows. For necessity, choose constant kernels for which the relevant bracket in~\eqref{eq:affine-correction} is nonzero, and apply the linear-independence argument of Proposition~\ref{prop:closure} to each exponent.
\end{proof}

\begin{remark}[Inverse kernels]
An inverse kernel lies outside Proposition~\ref{prop:affine-closure}. The substitution of its proof adds \(v\bigl(\rho k_0+\sqrt{1-\rho^2}\,k_1\bigr)x^{2\gamma-r}\) to the drift, so a drift family is closed under every inverse kernel if and only if \(2\gamma-r\in\{p_j\}\). The kernel is unbounded where the asset volatility approaches zero, and its validity depends on the lower boundary of the state. For Heston variance the correction is a constant that moves \(\kappa\theta\), which is the risk-premium specification with intercepts. \citet{CheriditoFilipovicKimmel2007} analyse this specification for affine models. With nonzero intercepts, the condition for the absence of arbitrage that \citet[Section~7.1]{HestonJacobsKim2026} recall is that zero is inaccessible for the variance under both measures. For quadratic-drift lognormal volatility the correction is also a constant, and it moves the constant coefficient \(A\) of the drift. With constant \(k_i\), the kernel is valid if and only if the moved coefficient is nonnegative (Appendix~\ref{app:inverse}).
\end{remark}

Table~\ref{tab:kernel-closure} applies the rule to the seven diffusion specifications of Section~\ref{sec:diffusions}. Signed Gaussian volatility and quadratic-drift lognormal volatility are closed under both proportional and deterministic kernels. Heston and the 3/2 model are closed under proportional kernels and not under deterministic kernels. A constant market price of risk or a quanto adjustment with deterministic exchange-rate volatility adds a \(\sqrt V\) term to the Heston drift, and the volatility risk premium of \citet{Heston1993}, which is proportional to variance, corresponds to a proportional kernel. The exponential-OU, linear-drift lognormal and GARCH-diffusion families are closed under deterministic kernels and not under proportional kernels. A deterministic shift of the driving Brownian motion moves the linear coefficient, or the OU mean, and the drift stays inside the family. The last column of the table adds the inverse exponent \(2\gamma-r\). Heston, the 3/2 model and both lognormal families contain it, and quadratic-drift lognormal volatility is the only specification that is closed under all three kernel types.

\begin{table}[htbp]\centering\small
\setlength{\tabcolsep}{4pt}
\renewcommand{\arraystretch}{1.2}
\caption{Only quadratic-drift lognormal volatility is closed under the three kernel types of Definition~\ref{def:kernels}. Signed Gaussian volatility is the only other specification that is closed under every affine kernel (Proposition~\ref{prop:affine-closure} and the remark that follows it). The correction exponents \((r,\gamma,2\gamma-r)\) of Definition~\ref{def:correction-exponents} belong to the proportional, deterministic and inverse kernels, in the state variable.}\label{tab:kernel-closure}
\vspace{4pt}
\begin{tabular}{@{}P{31mm}P{21mm}P{25mm}P{22mm}P{27mm}P{17mm}@{}}
\toprule
Specification and state & Drift exponents & Correction exponents & Proportional kernels & Deterministic kernels & Inverse kernels\\
\midrule
Signed Gaussian, \(Y\) & \(\{0,1\}\) & \((1,0,-1)\) & Yes & Yes & No\\
Exponential OU, \(\sigma\) & not polynomial & \((2,1,0)\) & No & Yes, through the OU mean & No\\
Heston, \(V\) & \(\{0,1\}\) & \((1,\tfrac12,0)\) & Yes & No & Yes\\
Linear LogSV, \(\sigma\) & \(\{0,1\}\) & \((2,1,0)\) & No & Yes & Yes\\
GARCH diffusion, \(V\) & \(\{0,1\}\) & \((\tfrac32,1,\tfrac12)\) & No & Yes & No\\
3/2, \(V\) & \(\{1,2\}\) & \((2,\tfrac32,1)\) & Yes & No & Yes\\
Quadratic LogSV, \(\sigma\) & \(\{0,1,2\}\) & \((2,1,0)\) & Yes & Yes & Yes\\
\bottomrule\end{tabular}
\end{table}

For quadratic-drift lognormal volatility with the loadings \((\beta,\varepsilon)\) of~\eqref{eq:loading-bridge} and drift \(A+B\sigma-C\sigma^2\), the coefficient map under a kernel~\eqref{eq:affine-kernel} is
\begin{equation}
 A_N=A,\qquad
 B_N(t)=B+\beta c_0(t)+\varepsilon c_1(t),\qquad
 C_N(t)=C-\beta h_0(t)-\varepsilon h_1(t).
 \label{eq:numeraire-map}
\end{equation}

The constant coefficient is invariant under every affine kernel. Deterministic kernels move the linear coefficient, and proportional kernels move the quadratic coefficient. An inverse kernel with constant \(k_i\) moves the constant coefficient to \(A_N=A+\beta k_0+\varepsilon k_1\), and it is valid on every finite horizon if and only if \(A_N\geq0\) (Appendix~\ref{app:inverse}). Section~\ref{sec:quadratic} specialises~\eqref{eq:numeraire-map} to proportional risk prices (\(h_i=-\ell_i\)) and to the stock numeraire (\(h_0=1\), \(h_1=0\)). Table~\ref{tab:numeraires} lists the numeraires of the asset classes in which the model is used and the kernel that each one produces.

\begin{table}[!tb]\centering\small
\setlength{\tabcolsep}{4pt}
\renewcommand{\arraystretch}{1.2}
\caption{Each numeraire or measure change moves one coefficient of the quadratic drift. Numeraire and measure changes by asset class for quadratic-drift lognormal volatility. The Kernel column gives the pair \((\varphi_0,\varphi_1)\) of Definition~\ref{def:kernels} that produces the measure change of the row, on \((W^{(0)},W^{(1)})\) unless another pair of Brownian motions is named. The coefficient change follows from~\eqref{eq:numeraire-map} and, for the inverse kernel, from Appendix~\ref{app:inverse}. The last column gives the condition under which the density is valid on a finite horizon.}\label{tab:numeraires}
\vspace{4pt}
\begin{tabular}{@{}P{36mm}P{32mm}P{44mm}P{38mm}@{}}
\toprule
Application and numeraire & Kernel & Coefficient change & Validity\\
\midrule
Physical to pricing, proportional risk prices \(\lambda_i=\ell_i\sigma\) & \((-\ell_0\sigma,\,-\ell_1\sigma)\) & \(C_Q=C_P+\beta\ell_0+\varepsilon\ell_1\) & \mbox{\(C_Q\geq0\)} (Corollary~\ref{cor:pq})\\
Physical to pricing, constant risk prices \(\lambda_i\), so that \(\alpha_t=\lambda_0\sigma_t\) & \((-\lambda_0,\,-\lambda_1)\) & \(B_Q=B_P-\beta\lambda_0-\varepsilon\lambda_1\) & Always (Novikov's condition)\\
Physical to pricing, inverse risk prices \(\lambda_i=-k_i/\sigma\), so that \(\alpha_t=-k_0\) & \((k_0/\sigma,\,k_1/\sigma)\) & \(A_Q=A_P+\beta k_0+\varepsilon k_1\) & \mbox{\(A_Q\geq0\)} (Appendix~\ref{app:inverse})\\
Stock-numeraire measure of an equity, foreign measure of an exchange rate, coin measure of an inverse-settled option & \((\sigma,\,0)\) & \(C_S=C_Q-\beta\) & \mbox{\(C_Q\geq\beta\)} (Proposition~\ref{prop:martingale})\\
Inverse asset \(1/S\) under \(\QS\), back to the money-market measure & \((-\sigma,\,0)\) on \((W^{(0),S},W^{(1)})\) & \(C_Q=C_S+\beta\) & \mbox{\(C_Q\geq0\)} (standing assumption)\\
Quanto or composite payoff with deterministic exchange-rate volatility \(\sigma_X(t)\) & Deterministic, proportional to \(\sigma_X(t)\) & \(B\) moves, \(C\) is unchanged & Always (Novikov's condition)\\
\(T\)-forward measure under deterministic bond volatility & Deterministic & \(B\) moves, \(C\) is unchanged & Always (Novikov's condition)\\
Annuity measure in the factor Heath--Jarrow--Morton model of \citet{SeppRakhmonovFHJM2025}, in the notation of that paper & \(\sigma_t\,\mathbf C^{\top}L_X(t)\) on the rate factors & \mbox{\(C_A=\kappa_2-\vec\beta(t)^{\top}\mathbf C^{\top}L_X(t)\)}, state dependent through \(L_X\) & \mbox{\(\kappa_2>\vec\beta(t)^{\top}\mathbf C^{\top}L_X(t)\)}, imposed in that paper\\
\bottomrule\end{tabular}
\end{table}

Closure decides the algebra, and each row of Table~\ref{tab:numeraires} still needs a valid density on the horizon of the application. A bounded deterministic kernel satisfies Novikov's condition \citep[Corollary~3.5.13]{KaratzasShreve1991}, so its density is valid, and volatility stays nonexplosive under the new measure because the two measures are equivalent. For a proportional kernel with constant \(h_i\), the argument of Corollary~\ref{cor:pq} shows that the density is valid if and only if \(C_N\geq0\). For time-dependent \(h_i\), the condition \(C_N(t)\geq0\) on the horizon is sufficient, by comparison with the auxiliary diffusion of Appendix~\ref{app:proof} with \(D=0\). The annuity kernel of the factor Heath--Jarrow--Morton model is proportional to volatility, with a coefficient that depends on the rate state through the gradient \(L_X\) of the log-annuity. It therefore lies outside Proposition~\ref{prop:affine-closure}. \citet{SeppRakhmonovFHJM2025} impose the bound in the last row of Table~\ref{tab:numeraires} so that the volatility equation under the annuity measure has a strong solution. For swaption valuation they freeze the rate state along its expected path, and the quadratic coefficient becomes a deterministic function of time as in~\eqref{eq:numeraire-map}. An interest-rate yield is not a traded numeraire, so the rates row refers to the annuity. Once the stock-numeraire density is valid, Bayes' rule gives \(\E^{\QS}[S_0/S_T\mid\mathcal F_t]=S_0/S_t\) for \(t\leq T\), and an inverse-settled payoff is priced under that measure \citep{LucicSepp2024}. \citet{SeppRakhmonovRoughLogSV2026} apply the same algebra inside a Volterra kernel.

\begin{remark}[Pricing-kernel reading]
For quadratic-drift lognormal volatility the three kernel types correspond to three factors of a pricing kernel. Let the density~\eqref{eq:density} have the form
\begin{equation}
 L_t=(S_t/S_0)^{-\chi_0}\,f(\sigma_t)\,\Lambda_t,\qquad f(s)=s^{\chi_1}\exp(\chi_2 s-\chi_3/s),
\end{equation}
with constants \(\chi_0,\chi_1,\chi_2,\chi_3\) and a positive process \(\Lambda\) of finite variation. It\^o's formula gives the kernel
\begin{equation}
 \varphi_0=-\chi_0\sigma+\beta\bigl(\chi_1+\chi_2\sigma+\chi_3/\sigma\bigr),\qquad
 \varphi_1=\varepsilon\bigl(\chi_1+\chi_2\sigma+\chi_3/\sigma\bigr),
 \label{eq:three-factor-kernel}
\end{equation}
and the three types move the three drift coefficients,
\begin{equation}
 A_Q=A_P+\chi_3 v^2,\qquad B_Q=B_P+\chi_1 v^2,\qquad C_Q=C_P+\chi_0\beta-\chi_2 v^2.
 \label{eq:three-factor-map}
\end{equation}
The exponent \(\chi_0\) is the aversion to index risk and \(\chi_2\) is the aversion to volatility risk, in the sense of \citet{HestonJacobsKim2026} with volatility in place of variance. With \(\beta<0\), positive values of both lower the quadratic coefficient and raise the drift of volatility under the pricing measure at every state. For \(\chi_0=0\) the stationary density~\eqref{eq:speed-density} under \(Q\) is proportional to the density under \(P\) multiplied by \(f(s)^2\), when both exist. The laws of Proposition~\ref{prop:stationary} are therefore the exponential family generated by the volatility factor of the pricing kernel. \citet{DeSpiegeleerEtAl2026} use a parametrised pricing kernel in the opposite direction. They calibrate a return model together with its pricing kernel to an option surface and recover the physical distribution of returns.
\end{remark}

\section{Comparison of diffusion specifications}
\label{sec:diffusions}

In this section model parameters refer to the pricing measure \(Q\), unless another measure is stated. Parameters with the same symbol in different models are not identified across models. We take positive initial states for positive-state models (a finite real initial state for signed Gaussian volatility), positive \(\kappa,\theta,\nu\) in the conventional mean-reverting specifications, and \(\rho\in[-1,1]\). As in~\eqref{eq:physical-price}--\eqref{eq:physical-vol}, the asset return loads on \(W^{(0)}\) and the volatility noise on \(\rho\dd W^{(0)}+\sqrt{1-\rho^2}\dd W^{(1)}\), so that \(\rho\) is the instantaneous correlation of the two. The boundary cases of quadratic-drift lognormal volatility are treated separately in Section~\ref{sec:quadratic}.

\subsection{Signed Gaussian volatility}

For the signed Gaussian specification of \citet{SteinStein1991} and its correlated extension by \citet{SchobelZhu1999},
\begin{equation}
 \frac{\dd S_t}{S_t}=Y_t\dd W_t^{(0)},\qquad
 \dd Y_t=\kappa(\theta-Y_t)\dd t+\nu\bigl(\rho\dd W_t^{(0)}+\sqrt{1-\rho^2}\dd W_t^{(1)}\bigr).
 \label{eq:gaussian-vol}
\end{equation}
The coefficient \(Y\) is signed. Its stationary law under the stated baseline parameters is Gaussian, so it is not a strictly positive volatility factor. Under the stock candidate its drift is
\begin{equation}
 \kappa\theta+(\rho\nu-\kappa)Y,
 \label{eq:gaussian-stock-drift}
\end{equation}
which is linear and nonexplosive. Thus the discounted asset is a true martingale for both signs of \(\rho\), as in \citet[Proposition~5.7 of arXiv:1310.0092v3]{BernardCuiMcLeish2017}. A physical specification whose excess drift remains nonzero at \(Y=0\) can produce a singular risk price \(\alpha/Y\), which is the arbitrage observation of \citet{WongHeyde2006}. That difficulty depends on the joint physical drift specification and does not rule out the pricing model or its stock-numeraire change. Under the alternative compatible choice \(\lambda_i=\ell_iY\), the volatility drift remains linear.
\citet{LiptonSepp2008} solve this specification and the Heston model with the Kelvin-wave form of the affine transform ansatz and discuss their implementation.

\subsection{Exponential OU and one-factor Bergomi volatility}

Let
\begin{equation}
 \dd Y_t=\kappa(m-Y_t)\dd t+\nu\bigl(\rho\dd W_t^{(0)}+\sqrt{1-\rho^2}\dd W_t^{(1)}\bigr),\qquad \sigma_t=e^{Y_t}.
 \label{eq:expou-state}
\end{equation}
It\^o's formula gives
\begin{equation}
 \dd\sigma_t=\sigma_t\left(\kappa m+\frac{\nu^2}{2}
                     -\kappa\log\sigma_t\right)\dd t
                   +\nu\sigma_t\bigl(\rho\dd W_t^{(0)}+\sqrt{1-\rho^2}\dd W_t^{(1)}\bigr).
 \label{eq:expou}
\end{equation}
Under the stock candidate the drift gains \(+\rho\nu\sigma^2\). For \(\rho>0\) this creates an explosive direction for the auxiliary diffusion, and for \(\rho\leq0\) it does not. The discounted asset is therefore a true martingale precisely for \(\rho\leq0\), under the stated nondegenerate specification \citep{Sin1998,Jourdain2004,LionsMusiela2007}. The original \(Q\)-volatility remains nonexplosive in either case, and its own stationary law is lognormal.

Under a physical-to-pricing transformation with \(\lambda_i=\ell_i\sigma\), the correction is instead
\begin{equation}
 -\nu\bigl(\rho\ell_0+\sqrt{1-\rho^2}\ell_1\bigr)\sigma^2.
 \label{eq:expou-kernel-correction}
\end{equation}
The pure exponential-OU family is therefore generally not closed under that transformation. This statement is different from the martingale criterion for an exponential-OU model specified directly under \(Q\).

A one-factor Bergomi model with an exponential kernel \citep{Bergomi2005,Bergomi2016} can be represented using an OU factor and a deterministic volatility multiplier. Its forward-curve normalisation must be retained when identifying the corresponding specification, because an arbitrary initial forward curve does not give a time-homogeneous stationary exponential-OU process. The same quadratic correction mechanism explains the difficulty with positive correlation in the usual nondegenerate exponential-Gaussian setting.

\subsection{Heston variance}

The specification of \citet{Heston1993} is
\begin{equation}
 \frac{\dd S_t}{S_t}=\sqrt{V_t}\dd W_t^{(0)},\qquad
 \dd V_t=\kappa(\theta-V_t)\dd t+\nu\sqrt{V_t}\bigl(\rho\dd W_t^{(0)}+\sqrt{1-\rho^2}\dd W_t^{(1)}\bigr).
 \label{eq:heston}
\end{equation}
The stock-candidate variance drift becomes
\begin{equation}
 \kappa\theta-(\kappa-\rho\nu)V.
 \label{eq:heston-stock-drift}
\end{equation}
It remains linear, so the auxiliary nonnegative process of Cox--Ingersoll--Ross (CIR) type cannot explode in finite time. The discounted asset is a true martingale for all \(\rho\) under the stated parameters \citep[Proposition~2.5]{AndersenPiterbarg2007}. This result does not require \(\kappa-\rho\nu>0\).

The Feller condition, stationarity under the baseline measure and stationarity under the stock-numeraire measure are distinct conditions. The condition \(2\kappa\theta\geq\nu^2\) makes zero unattainable from \(V_0>0\), including equality. For \(0<2\kappa\theta<\nu^2\), zero is attainable, and the usual nonnegative CIR solution reflects there instantaneously and is not absorbed. Positive \(\kappa\) gives a stationary Gamma law under the baseline measure. Positive \(\kappa-\rho\nu\) gives stationary mean reversion under the stock-numeraire measure. Failure of the last condition does not imply finite-horizon explosion or loss of stock martingality.

With physical risk prices proportional to \(\sqrt V\), the constant drift coefficient \(\kappa\theta\) is unchanged, and only the linear coefficient changes. Thus the Feller product is preserved under this particular transformation. These risk prices are regular at zero, and the singular expression associated with a fixed nonzero physical excess drift describes a different model assumption, the inverse kernel of Definition~\ref{def:kernels}.

\subsection{Multiplicative noise with linear drift}

For the linear-drift lognormal volatility of \citet{KarasinskiSepp2012}, write
\begin{equation}
 \dd\sigma_t=\kappa(\theta-\sigma_t)\dd t+
 \beta\sigma_t\dd W_t^{(0)}+\varepsilon\sigma_t\dd W_t^{(1)},
 \qquad v^2=\beta^2+\varepsilon^2>0.
 \label{eq:linear-logsv}
\end{equation}
The stock correction is \(+\beta\sigma^2\). The true-martingale condition is \(\beta\leq0\), and the transformed drift generally leaves the linear family. This model is a boundary case of Section~\ref{sec:quadratic}. The multiplicative factor on both Brownian loadings is essential. Its stationary law is inverse-Gamma with shape \(1+2\kappa/v^2\), and the second moment of the variance \(\sigma^2\) is finite if and only if \(3v^2<2\kappa\).
Lognormal SABR \citep{HaganEtAl2002}, the driftless case \(A=B=C=0\) of~\eqref{eq:quad-vol} with unit price elasticity, is a second boundary case. Proposition~\ref{prop:martingale} gives a true martingale if and only if \(\beta\leq0\), and Proposition~\ref{prop:stationary} gives no invariant law.

\subsection{GARCH diffusion}

The GARCH diffusion specifies variance rather than volatility, with
\(\dd S_t/S_t=\sqrt{V_t}\dd W_t^{(0)}\) and
\begin{equation}
 \dd V_t=\kappa(\theta-V_t)\dd t+\nu V_t\bigl(\rho\dd W_t^{(0)}+\sqrt{1-\rho^2}\dd W_t^{(1)}\bigr).
 \label{eq:garch}
\end{equation}
Its stock correction is \(+\rho\nu V^{3/2}\), and its true-martingale condition is \(\rho\leq0\) \citep[Proposition~2.5]{AndersenPiterbarg2007}. The stationary variance is inverse-Gamma with shape \(1+2\kappa/\nu^2\), so its second moment is finite if and only if \(\nu^2<2\kappa\). Evidence about this linear-diffusion variance model, such as the comparison of \citet{ChristoffersenJacobsMimouni2010}, should not be presented as a direct empirical comparison of every model with multiplicative volatility noise.

\subsection{The 3/2 variance model}

With \(\dd S_t/S_t=\sqrt{V_t}\dd W_t^{(0)}\), consider the model of \citet{Lewis2000} and \citet{CarrSun2007},
\begin{equation}
 \dd V_t=(aV_t-cV_t^2)\dd t+\nu V_t^{3/2}\bigl(\rho\dd W_t^{(0)}+\sqrt{1-\rho^2}\dd W_t^{(1)}\bigr),
 \qquad a>0,\quad c>0,\quad \nu>0.
 \label{eq:threehalves}
\end{equation}
The conventional parametrisation is \(a=\kappa\theta,\ c=\kappa\).
For \(\Xi=1/V\), It\^o's formula gives
\begin{equation}
 \dd \Xi_t=(c+\nu^2-a\Xi_t)\dd t-\nu\sqrt{\Xi_t}\bigl(\rho\dd W_t^{(0)}+\sqrt{1-\rho^2}\dd W_t^{(1)}\bigr).
 \label{eq:reciprocal-cir}
\end{equation}
Thus \(\Xi\) is a positive CIR process and the baseline variance is positive, nonexplosive and admits a stationary law. Its invariant law is inverse-Gamma with shape \(2+2c/\nu^2\) and scale \(2a/\nu^2\). A deterministic initial state need not have this invariant distribution.

Under the stock candidate \(c\) becomes \(c_S=c-\rho\nu\). Non-attainment of zero by the reciprocal CIR process requires
\begin{equation}
 c-\rho\nu\geq-\frac{\nu^2}{2}.
 \label{eq:threehalves-martingale}
\end{equation}
This is the stock-martingality condition \citep[Proposition~3.1 of arXiv:1203.5903v3]{BaldeauxBadran2014}, including equality. It is weaker than \(c\geq\rho\nu\). On the admissible transformed domain \(c_S\geq-\nu^2/2\), the reciprocal process still has a stationary Gamma law because \(a>0\), although the corresponding variance moments may be infinite. More precisely, its stationary variance law is \(\mathrm{IG}(2+2c_S/\nu^2,2a/\nu^2)\). At \(c_S=-\nu^2/2\) its shape is one, so the law exists but its mean variance is infinite. This is compatible with finite-horizon stock martingality.

With risk prices proportional to \(\sqrt V\), the physical-to-pricing correction also has degree two in \(V\), so the polynomial drift family is closed. Restricting every transformed quadratic coefficient to be positive would impose an additional condition beyond nonexplosion. The power-law stationary tail does not violate positivity, nonexplosion or stationarity, and it is relevant to a separate moment or empirical-fit criterion.

\subsection{Summary for diffusion models}

Table~\ref{tab:scorecard} applies the conditions of Section~\ref{sec:framework} to the seven specifications. Its closure column summarises Table~\ref{tab:kernel-closure} and refers to the displayed drift family. The martingale conditions concern every finite horizon. They are the conditions under which the stock-candidate corrections of the preceding subsections keep the auxiliary state nonexplosive. The sign restrictions assume nonzero volatility noise. The stationary laws refer to the baseline \(Q\)-specifications. They are invariant laws and differ from the finite-time laws that start from deterministic initial states.

Exponential OU, linear-drift lognormal volatility and the GARCH diffusion require nonpositive dependence. Heston and the 3/2 model admit positive dependence and are not closed under deterministic kernels, and the Heston variance stays positive only under the Feller condition. Signed Gaussian volatility is closed under every affine kernel and has no positive state. Quadratic-drift lognormal volatility admits positive \(\beta\) up to \(C\), keeps a positive state, and has a stationary law with all moments when \(A\) and \(C\) are positive. For linear-drift lognormal volatility and the GARCH diffusion, the finite second moment of variance is a parameter restriction.

Definition~\ref{def:robust} therefore selects three specifications for an application with proportional and inverse kernels: Heston under the Feller condition, the 3/2 model and quadratic LogSV, each within the parameter conditions of Table~\ref{tab:scorecard} and with valid densities. If the application also uses a deterministic kernel, quadratic LogSV is the only robust specification. A quanto adjustment, a forward measure and a constant risk price give such a kernel (Table~\ref{tab:numeraires}).

{\small
\setlength{\tabcolsep}{3pt}
\renewcommand{\arraystretch}{1.2}
\begin{longtable}{@{}P{25mm}P{17mm}P{23mm}P{22mm}P{40mm}P{21mm}@{}}
\caption{Quadratic-drift lognormal volatility is the only specification that is closed under the three kernel types with a positive state and both signs of dependence. Closure refers to proportional (prop.), deterministic (det.) and inverse (inv.) kernels (Table~\ref{tab:kernel-closure}). Martingale conditions concern every finite horizon. Stationary laws refer to the baseline \(Q\)-specification with positive \(\kappa,\theta,\nu\), and \(a,c>0\) for the 3/2 model. GIG denotes the generalised inverse Gaussian law and \(\mathrm{IG}\) the inverse-Gamma law, with the shape as first and the scale as second argument. The last column concerns the stationary second moment of the variance, which is \(\sigma^2\) or \(Y^2\) for a volatility state.}\label{tab:scorecard}\\
\toprule
Specification and state & Closed under & True-martingale condition & Positive state & Stationary law & Finite \(\E[V^2]\)\\
\midrule
\endfirsthead
\multicolumn{6}{l}{\small Table~\thetable\ continued}\\
\toprule
Specification and state & Closed under & True-martingale condition & Positive state & Stationary law & Finite \(\E[V^2]\)\\
\midrule
\endhead
\bottomrule
\endfoot
Signed Gaussian, \(Y\) & prop., det. & All \(\rho\) & No & \(Y\sim N(\theta,\nu^2/(2\kappa))\) & Yes\\
Exponential OU, \(\sigma\) & det. & \(\rho\leq0\) & Yes & \(\log\sigma\sim N(m,\nu^2/(2\kappa))\) & Yes\\
Heston, \(V\) & prop., inv. & All \(\rho\) & If and only if \(2\kappa\theta\geq\nu^2\) & Gamma, shape \(2\kappa\theta/\nu^2\), rate \(2\kappa/\nu^2\) & Yes\\
Linear LogSV, \(\sigma\) & det., inv. & \(\beta\leq0\) & Yes & \(\sigma\sim\mathrm{IG}(1+2\kappa/v^2,\,2\kappa\theta/v^2)\) & If and only if \(3v^2<2\kappa\)\\
GARCH diffusion, \(V\) & det. & \(\rho\leq0\) & Yes & \(V\sim\mathrm{IG}(1+2\kappa/\nu^2,\,2\kappa\theta/\nu^2)\) & If and only if \(\nu^2<2\kappa\)\\
3/2, \(V\) & prop., inv. & \(c-\rho\nu\geq-\nu^2/2\) & Yes & \(V\sim\mathrm{IG}(2+2c/\nu^2,\,2a/\nu^2)\) & Yes\\
Quadratic LogSV, \(\sigma\) & prop., det., inv. & \(C-\beta\geq0\), with \(C\geq0\) & Yes & GIG for \(A,C>0\) (Proposition~\ref{prop:stationary}) & Yes, for \(A,C>0\)\\
\end{longtable}
}

\section{Quadratic-drift lognormal volatility}
\label{sec:quadratic}

\subsection{Polynomial coordinates and measure changes}

We consider
\begin{align}
 \frac{\dd S_t}{S_t}&=\sigma_t\dd W_t^{(0)},\label{eq:quad-price}\\
 \dd\sigma_t&=(A+B\sigma_t-C\sigma_t^2)\dd t+
       \beta\sigma_t\dd W_t^{(0)}
       +\varepsilon\sigma_t\dd W_t^{(1)},\label{eq:quad-vol}\\
 v^2&=\beta^2+\varepsilon^2>0,\qquad S_0,\sigma_0>0.\nonumber
\end{align}
Here \(A,C\geq0\), \(B\in\RR\), and the Brownian motions are independent.
The familiar parametrisation satisfies
\begin{equation}
 A=\kappa_1\theta,\qquad B=\kappa_2\theta-\kappa_1,\qquad C=\kappa_2.
 \label{eq:polynomial-map}
\end{equation}
The term lognormal describes the multiplicative diffusion coefficient and does not assert lognormal marginal distributions.

Under the proportional risk prices of Section~\ref{sec:framework},
\begin{equation}
 A_Q=A_P,\qquad B_Q=B_P,\qquad
 C_Q=C_P+\beta\ell_0+\varepsilon\ell_1.
 \label{eq:pq-map}
\end{equation}
The stock candidate changes only
\begin{equation}
 C_S=C_Q-\beta.
 \label{eq:qs-map}
\end{equation}
Thus a linear volatility drift is generally enlarged by the transformation, whereas a quadratic drift can absorb it, which is Proposition~\ref{prop:closure} with \(\gamma=1\).

For \(A,C>0\), a positive factorisation is recovered by
\begin{equation}
 \theta=\frac{B+\sqrt{B^2+4AC}}{2C},\qquad
 \kappa_1=\frac{A}{\theta},\qquad \kappa_2=C.
 \label{eq:mean-reversion-map}
\end{equation}
A proportional kernel keeps \(A,B\) fixed and replaces \(C\) by \(C'\), so for \(A,C'>0\) the corresponding factor parameters are
\begin{equation}
 \theta'=\frac{B+\sqrt{B^2+4AC'}}{2C'},\qquad
 \kappa_1'=\frac{A}{\theta'},\qquad \kappa_2'=C'.
 \label{eq:factor-measure-map}
\end{equation}
Thus \(\theta\) and \(\kappa_1\) are generally not invariant across measures. For \(A>0,C'=0,B<0\), the positive mean-reverting factorisation instead has \(\kappa_1'=-B\) and \(\theta'=-A/B\). A linear drift with \(B\geq0\) is nonexplosive but has no conventional positive-\(\kappa_1'\) mean-reverting factorisation. At \(A=0\) and \(C>0\) the formulas give \(\theta=B/C\) and \(\kappa_1=0\) when \(B>0\), and they are not used when \(B\leq0\). Polynomial coordinates therefore separate family closure from the parameter restrictions imposed for a particular application.

\subsection{Nonexplosion and stock martingality}

The condition of the next proposition has a direct reading. The stock-numeraire measure gives more weight to paths on which the stock rises, and for \(\beta>0\) volatility rises on these paths, so the quadratic coefficient of the volatility drift falls from \(C\) to \(C-\beta\). A nonnegative value keeps volatility finite. A negative value is a positive feedback of order \(\sigma^2\), under which auxiliary volatility explodes in finite time with positive probability, and this probability is the fraction of \(S_0\) that is missing from \(\E^Q[S_T]\).

\begin{proposition}[Finite-horizon martingality]
\label{prop:martingale}
Under~\eqref{eq:quad-price}--\eqref{eq:quad-vol}, volatility has a unique global strong solution in \((0,\infty)\). The discounted asset is a true martingale on every finite horizon if and only if
\begin{equation}
 C-\beta\geq0.
 \label{eq:quad-martingale}
\end{equation}
If \(C-\beta<0\), then \(\E^Q[S_T]<S_0\) for every \(T>0\).
\end{proposition}

The threshold agrees with \citet[Proposition~4.1]{CarrWillems2019} and the model analysis of \citet{SeppRakhmonovLogSV}. Appendix~\ref{app:proof} supplies a boundary calculation in the polynomial coordinates used here, including \(A=0\), arbitrary \(B\), and \(C=\beta\). The proof establishes the measure change through stopped densities. The process that explodes is the auxiliary volatility, and the original asset price does not explode.

\begin{corollary}[Proportional physical-to-pricing risk prices]
\label{cor:pq}
Suppose the physical volatility has \(A\geq0,C_P\geq0\), \(B\in\RR\), \(v>0\) and \(\sigma_0>0\). With \(\lambda_i=\ell_i\sigma\), the density~\eqref{eq:density} defines an equivalent measure on every finite horizon if and only if
\begin{equation}
 C_Q=C_P+\beta\ell_0+\varepsilon\ell_1\geq0.
 \label{eq:cq-nonneg}
\end{equation}
If the physical excess drift of the asset is~\eqref{eq:compatible-risk-premium}, the discounted asset under the resulting measure is a true martingale if and only if \(C_Q-\beta\geq0\) holds as well.
\end{corollary}

\begin{proof}
Stop the density when volatility first reaches \(n\). The stopped risk prices are bounded, so Novikov's condition holds. The auxiliary volatility drift is \(A+B\sigma-C_Q\sigma^2\). The boundary analysis in Appendix~\ref{app:proof} shows that this diffusion is conservative precisely for \(C_Q\geq0\). Passing through the stopped densities gives total mass one exactly in that case. The density is strictly positive on finite horizons, so the two measures are equivalent. Proposition~\ref{prop:martingale} then applies under \(Q\).
\end{proof}

\begin{remark}
The two inequalities in Corollary~\ref{cor:pq} answer different questions. The first validates the physical-to-pricing density, and the second validates the stock density under that pricing measure. Neither one alone guarantees a stationary volatility law.
\end{remark}

A calibration under \(Q\) that searches over \(C_Q\geq\max(\beta,0)+m_C\) with \(m_C\geq0\) stays inside the domain of Proposition~\ref{prop:martingale}, because \(C_Q\geq0\) keeps volatility regular and \(C_Q\geq\beta\) keeps the discounted asset a true martingale. The calibrations of Section~\ref{sec:evidence-fits} impose \(\beta\leq C_Q\), with \(C_Q\) fixed at the historical \(\kappa_2\). If a separately estimated latent physical volatility model has \(C_P=0\), it is compatible with a valid pricing model provided the projected risk price satisfies \(\beta\ell_0+\varepsilon\ell_1\geq\max(\beta,0)\). An inverse-settled contract, for which the stock numeraire is the pricing numeraire \citep{LucicSepp2024}, needs \(C_Q\geq\beta\) and nothing weaker, because by Proposition~\ref{prop:martingale} a violation produces an expectation defect at every maturity, including the shortest.

The stock-numeraire measure also leads back to its starting point. Under \(\QS\) the inverse asset \(1/S\) is a local martingale, volatility has loading \(-\beta\) on the return noise of \(1/S\), and its quadratic coefficient is \(C_S=C_Q-\beta\). Proposition~\ref{prop:martingale} then gives the martingale condition \(C_S\geq-\beta\) for \(1/S\), which is \(C_Q\geq0\) and holds on the whole admissible domain. For an exchange rate, the domestic and foreign pricing problems are therefore two parametrisations of one model inside the family, with martingale conditions \(C_Q\geq\beta\) and \(C_Q\geq0\).

\begin{corollary}[Martingality across pricing measures]
\label{cor:kernel-martingale}
Let \(Q\) be a pricing measure under which~\eqref{eq:quad-price}--\eqref{eq:quad-vol} hold with \(A,C\geq0\). Let \(Q'\) be defined on \(\mathcal F_T\) by a valid kernel \(\varphi=(0,\varphi_1)\) of one of the three types of Definition~\ref{def:kernels}, with a constant coefficient \(c_1\), \(k_1\) or \(h_1\). Under \(Q'\) the asset keeps the dynamics~\eqref{eq:quad-price}, and the drift coefficients of volatility are
\begin{equation}
 (A,\;B+\varepsilon c_1,\;C),\qquad (A+\varepsilon k_1,\;B,\;C),\qquad (A,\;B,\;C-\varepsilon h_1)
 \label{eq:kernel-type-maps}
\end{equation}
for a deterministic, an inverse and a proportional kernel. The discounted asset is a true martingale under \(Q'\) on \([0,T]\) if and only if the quadratic coefficient under \(Q'\) is at least \(\beta\). Deterministic and inverse kernels therefore preserve the true-martingale property and its failure. A proportional kernel preserves them if and only if \(C-\beta\) and \(C-\varepsilon h_1-\beta\) are both nonnegative or both negative.
\end{corollary}

\begin{proof}
The kernel does not act on \(W^{(0)}\), so the asset keeps~\eqref{eq:quad-price} under \(Q'\). The coefficient maps are~\eqref{eq:numeraire-map} and the inverse map that follows it, with \(c_0=h_0=k_0=0\). A deterministic kernel is valid by Novikov's condition. An inverse kernel is valid if and only if \(A+\varepsilon k_1\geq0\) (Appendix~\ref{app:inverse}), and a proportional kernel is valid if and only if \(C-\varepsilon h_1\geq0\), by the argument of Corollary~\ref{cor:pq}. In each case the model under \(Q'\) belongs to the family~\eqref{eq:quad-vol} with nonnegative constant and quadratic coefficients, and Proposition~\ref{prop:martingale} applies under \(Q'\).
\end{proof}

Corollary~\ref{cor:kernel-martingale} places the model in the invariance framework of \citet{JarrowProtterSanMartin2022}. Their Theorem~3.2 gives invariance of the strict-local-martingale property under bounded kernels, which covers the deterministic type. The inverse kernel is unbounded near zero volatility and still preserves the property, because it moves only the constant coefficient. Their counterexample (Remark~6) is~\eqref{eq:quad-vol} with \(A=B=0\) and \(\beta=\rho\in(0,1)\), and its parameter is \(-C\). The asset is a strict local martingale at \(C=0\) and a true martingale for \(C\geq\rho\), and a proportional kernel links the two measures. Proposition~\ref{prop:martingale} gives the threshold \(C\geq\beta\) for every \(A\geq0\) and \(B\), including the range \(0<C<\rho\) that Remark~6 does not treat.

The coefficient maps of Section~\ref{sec:numeraires} and Proposition~\ref{prop:martingale} have a direct consequence for an asset with positive return--volatility dependence. Suppose that the historical dynamics have \(\beta>0\) and a quadratic coefficient \(C_P<\beta\). A pricing measure with deterministic or inverse premia has \(C_Q=C_P<\beta\), and the asset price is a strict local martingale under it. Only a proportional premium can make the asset price a true martingale, and it has to raise the quadratic coefficient by at least \(\beta-C_P\). A smaller premium creates a bubble in the sense of \citet{JarrowProtterSanMartin2022}. Gold provides an example of persistent positive observed return--volatility dependence from 2023 to 2025 (Section~\ref{sec:empirical-beta}). The observed dependence does not establish that the latent coefficients satisfy \(C_P<\beta\) (Section~\ref{sec:observations}). In the historical estimates of quadratic LogSV behind the calibrations of Section~\ref{sec:evidence-fits}, \(C_P\) exceeds \(\beta_P\) by at least 4.17 on all \panelSurfaces{} surfaces. The condition binds when the speeds are free, and the option calibrations of Section~\ref{sec:historical} then end at \(C=\beta\) on 9 surfaces.

\subsection{Stationary distributions and their boundaries}

The law of the GIG case below agrees with \citet[Proposition~3.1]{CarrWillems2019}. The polynomial coordinates also allow us to state both zero-coefficient boundaries explicitly.

\begin{proposition}[Invariant laws]
\label{prop:stationary}
For~\eqref{eq:quad-vol}, an invariant probability on \((0,\infty)\), when it exists, is unique. Its density is proportional to
\begin{equation}
 \pi_\sigma(s)\ \propto\
 s^{2B/v^2-2}\exp\left(-\frac{2A}{v^2s}-\frac{2Cs}{v^2}\right).
 \label{eq:speed-density}
\end{equation}
The possibilities are:
\begin{enumerate}
\item \(A>0,C>0\), the GIG case: a generalised inverse Gaussian law for every \(B\in\RR\).
\item \(A>0,C=0\): an inverse-Gamma law with shape \(1-2B/v^2\) and scale \(2A/v^2\), precisely when \(B<v^2/2\).
\item \(A=0,C>0\): a Gamma law with shape \(2B/v^2-1\) and rate \(2C/v^2\), precisely when \(B>v^2/2\).
\item \(A=C=0\): no invariant probability on \((0,\infty)\).
\end{enumerate}
\end{proposition}

\begin{proof}
The expression~\eqref{eq:speed-density} is proportional to the speed density of the conservative regular diffusion. A finite speed measure yields its invariant probability. With \(A,C>0\), exponential damping makes the integral finite at both boundaries. With \(C=0\), integrability at infinity requires \(2B/v^2-2<-1\). With \(A=0\), integrability at zero requires \(2B/v^2-2>-1\). If both coefficients vanish, the two inequalities are incompatible. At either critical shape-zero value the integral diverges. These statements concern the open state space \((0,\infty)\). If \(A=0\) and the state space is enlarged to include an absorbing zero, the point mass at zero is a different invariant measure.
\end{proof}

For the GIG case \(A,C>0\), set
\begin{equation}
 q=\frac{2A}{v^2},\qquad b=\frac{2C}{v^2},\qquad
 \eta=\frac{2B}{v^2}-1.
 \label{eq:gig-parameters}
\end{equation}
The normalised density and its log-state transformation are
\begin{align}
 \pi_\sigma(s)&=\frac{(b/q)^{\eta/2}}{2K_\eta(2\sqrt{qb})}
        s^{\eta-1}e^{-q/s-bs},\qquad s>0,\label{eq:gig}\\
 \pi_{\log\sigma}(y)&=\frac{(b/q)^{\eta/2}}{2K_\eta(2\sqrt{qb})}
        e^{\eta y-qe^{-y}-be^y},\qquad y\in\RR.\label{eq:loggig}
\end{align}
Here \(K_\eta\) is the modified Bessel function of the second kind. These normalising expressions require \(q,b>0\), and the boundary laws in Proposition~\ref{prop:stationary} are stated separately.

For the inverse-Gamma law of Proposition~\ref{prop:stationary}, \(\E_\pi[\sigma^k]<\infty\) if and only if \(k<1-2B/v^2\), which is its shape. For the Gamma law, the condition is \(k>1-2B/v^2\), which is minus its shape. Equality gives divergence in both cases. These are moments of the stationary volatility state. They do not establish moments of the stock price or the integrability of a superlinear payoff, which require separate analysis \citep[Proposition~4.2]{CarrWillems2019}.

All real moments exist in the GIG case, with
\begin{equation}
 \E_\pi[\sigma^k]=
 \left(\frac qb\right)^{k/2}
 \frac{K_{\eta+k}(2\sqrt{qb})}{K_\eta(2\sqrt{qb})}.
 \label{eq:gig-moments}
\end{equation}
The positive drift root \(\theta\) in~\eqref{eq:mean-reversion-map} exceeds the stationary mean in the GIG case. Indeed, with \(m_\pi=\E_\pi[\sigma]\), the stationary drift balance gives \(0=A+Bm_\pi-C\{m_\pi^2+\Var_\pi(\sigma)\}\), hence
\begin{equation}
 \theta-m_\pi=\frac{C\Var_\pi(\sigma)}{\kappa_1+Cm_\pi}>0.
 \label{eq:stationary-mean-gap}
\end{equation}
The required first and second moments are finite in the GIG case. The same identity applies at the proper Gamma boundary \(\kappa_1=0\), where \(2C\theta>v^2\) and \(m_\pi=\theta-v^2/(2C)\). It is not a second-moment argument for an inverse-Gamma law with divergent variance. If \(C=\beta\), stock-measure volatility has \(C_S=0\) and can be nonexplosive without being stationary.

Proposition~\ref{prop:stationary} ties the tail of the stationary law to the one coefficient that proportional kernels move. With \(A>0\), every \(C>0\) gives exponential damping at infinity and moments of all orders, and \(C=0\) gives a power tail with moments below order \(1-2B/v^2\) only. Proportional kernels leave \(A\) and \(B\) unchanged by~\eqref{eq:numeraire-map}. The same model can therefore have a GIG law under \(Q\), an inverse-Gamma law under the stock-numeraire measure when \(C_Q=\beta\) and \(B<v^2/2\), and no stationary law under that measure when \(C_Q=\beta\) and \(B\geq v^2/2\). A stationarity statement must specify its underlying measure, and historical index data applies to the physical measure (Section~\ref{sec:observations}).

\section{A spectral semi-analytic method}
\label{sec:method}

The comparison of Section~\ref{sec:practice} needs prices of European options in seven specifications, of which four have no closed-form transform. We use one method for all seven. The log-price enters the pricing equation only through its derivatives. An exponential of the log-price therefore factors out, and the transform of the log return solves a linear equation in one volatility coordinate. We discretise that coordinate by Chebyshev collocation and integrate time exactly. The option price is one Fourier integral of the transform, and we call the method semi-analytic in the sense of \citet{ItkinMuravey2022}.\footnote{The method is implemented in the module \path{stochvolmodels.pricers.chebyshev_pricer} of the StochVolModels package. Its tests compare the transform and the prices with the closed-form solutions of the Heston, signed Gaussian and 3/2 models and with an independent finite-difference solver.} For quadratic LogSV, \citet{SeppRakhmonovLogSV} derive an affine expansion of the same transform, and we follow their notation for the log-price, the transform variable and the option value.

\subsection{The return transform}

Sections~\ref{sec:framework} to~\ref{sec:quadratic} use the asset price \(S_t\) discounted by the money-market account, which has no drift under the pricing measure \(Q\). The price of the underlying itself grows at the risk-neutral drift. We follow \citet[Section~3]{SeppRakhmonovLogSV} and take this drift out of the dynamics. Let \(X_t=\log S_t\) be the zero-drift log-price. Let \(\bar r(T)\) be the risk-free rate integrated from the valuation date to the maturity \(T\), and let \(\bar\mu(T)\) be the risk-neutral drift integrated over the same period. The drift is \(\bar\mu(T)=\bar r(T)\) for a spot price without a yield, \(\bar\mu(T)=\bar r(T)-\bar q(T)\) for an asset with the integrated yield \(\bar q(T)\), and \(\bar\mu(T)=0\) when \(S_0\) is the quoted futures price of maturity \(T\). The price of the underlying at the maturity is \(e^{\bar\mu(T)+X_T}\), and its forward price is \(e^{\bar\mu(T)}S_0\). The discount factor is \(e^{-\bar r(T)}\).

We write each specification in a coordinate \(y\) of its volatility state. Under \(Q\),
\begin{equation}
 \dd X_t=-\tfrac12g(y_t)^2\dd t+g(y_t)\dd W_t^{(0)},\qquad
 \dd y_t=\mu_y(y_t)\dd t+\nu_y(y_t)\bigl(\rho\dd W_t^{(0)}+\sqrt{1-\rho^2}\dd W_t^{(1)}\bigr),
 \label{eq:method-sde}
\end{equation}
with \(X_0=\log S_0\), where \(g\) is the asset volatility, \(\mu_y\) and \(\nu_y\) are the drift and the diffusion of the coordinate, and \(\rho=\beta/v\) for the lognormal specifications. Table~\ref{tab:method-coefficients} lists the coordinate and the coefficients of the seven specifications as functions of \(y\). For the logarithmic coordinate \(y=\log(\sigma/\sigma_0)\) of quadratic LogSV, It\^o's formula turns the drift \(A+B\sigma-C\sigma^2\) of~\eqref{eq:quad-vol} into \(\mu_y(y)=Ae^{-y}/\sigma_0+B-C\sigma_0e^{y}-v^2/2\). The coordinate differs from the mean-adjusted volatility \(Y=\sigma-\theta\) of \citet{SeppRakhmonovLogSV}, which is a shift of the state. For a complex transform variable \(\Phi\) with \(-1\leq\operatorname{Re}\Phi\leq0\) and the time to maturity \(\tau\), the moment generating function of the log-price is
\begin{equation}
 G(\tau,X,y;\Phi)=\E^Q\bigl[e^{-\Phi X_\tau}\,\big|\,X_0=X,\,y_0=y\bigr]=e^{-\Phi X}E(\tau,y;\Phi).
 \label{eq:method-transform}
\end{equation}
The coefficients of~\eqref{eq:method-sde} do not depend on \(X\), so the exponential factors out, and \(E\) is the transform of the log return \(X_\tau-X\). For quadratic LogSV, \(G\) is the moment generating function of \citet[Section~4]{SeppRakhmonovLogSV}, and their affine expansions \(E^{[1]}\) and \(E^{[2]}\) approximate \(E\). The transform solves the linear equation
\begin{equation}
 \partial_\tau E=\tfrac12\nu_y^2\,\partial_{yy}E+\bigl(\mu_y-\Phi\rho g\nu_y\bigr)\partial_yE+\tfrac12\Phi(1+\Phi)g^2E,\qquad E(0,y;\Phi)=1,
 \label{eq:method-pde}
\end{equation}
which Appendix~\ref{app:method} derives. When the discounted asset is a true martingale, \(E(\tau,y;0)=E(\tau,y;-1)=1\) and \(|E|\leq1\) on the whole strip. We use these properties as diagnostics of an implementation.

\begin{table}[htbp]\centering\small
\caption{One operator covers the seven specifications. Coordinates and coefficients of the transform equation~\eqref{eq:method-pde} as functions of the coordinate \(y\), with the parameters of Section~\ref{sec:diffusions}. The asset volatility is \(g=\sqrt V\) for a variance state, \(g=\sigma\) for a volatility state and \(g=Y\) for signed Gaussian volatility. Every coordinate except the Heston variance is centred at the initial state, so that \(y_0=0\).}\label{tab:method-coefficients}
\vspace{4pt}
\renewcommand{\arraystretch}{1.25}
\begin{tabular}{@{}llllll@{}}\toprule
Specification & State & \(g(y)\) & \(\mu_y(y)\) & \(\nu_y^2(y)\) & \(\rho g(y)\nu_y(y)\)\\\midrule
Heston & \(V=y\) & \(\sqrt{y}\) & \(\kappa(\theta-y)\) & \(\nu^2y\) & \(\rho\nu y\)\\
Signed Gaussian & \(Y=Y_0+y\) & \(Y_0+y\) & \(\kappa(\theta-Y_0-y)\) & \(\nu^2\) & \(\rho\nu(Y_0+y)\)\\
Exponential OU & \(\sigma=\sigma_0e^{y}\) & \(\sigma_0e^{y}\) & \(\kappa(m-\log\sigma_0-y)\) & \(\nu^2\) & \(\rho\nu\sigma_0e^{y}\)\\
Linear LogSV & \(\sigma=\sigma_0e^{y}\) & \(\sigma_0e^{y}\) & \(\kappa(\theta e^{-y}/\sigma_0-1)-v^2/2\) & \(v^2\) & \(\beta\sigma_0e^{y}\)\\
Quadratic LogSV & \(\sigma=\sigma_0e^{y}\) & \(\sigma_0e^{y}\) & \(Ae^{-y}/\sigma_0+B-C\sigma_0e^{y}-v^2/2\) & \(v^2\) & \(\beta\sigma_0e^{y}\)\\
GARCH diffusion & \(V=V_0e^{y}\) & \(\sqrt{V_0}\,e^{y/2}\) & \(\kappa(\theta e^{-y}/V_0-1)-\nu^2/2\) & \(\nu^2\) & \(\rho\nu\sqrt{V_0}\,e^{y/2}\)\\
3/2 & \(V=V_0e^{y}\) & \(\sqrt{V_0}\,e^{y/2}\) & \(a-(c+\nu^2/2)V_0e^{y}\) & \(\nu^2V_0e^{y}\) & \(\rho\nu V_0e^{y}\)\\
\bottomrule\end{tabular}
\end{table}

\subsection{Collocation in the coordinate and exact integration in time}

We map a finite interval of the coordinate to \([-1,1]\) and represent \(E\) by its values \(\mathbf E=(E_0,\dots,E_n)\) at the \(n+1\) Chebyshev--Lobatto points \(y^{(0)},\dots,y^{(n)}\) of that interval. Between the points we use the polynomial interpolant through these values, in the barycentric form of \citet{BerrutTrefethen2004}, with the weights \(w_j=(-1)^j\) halved at the two ends. Differentiating the interpolant at the points gives \(\mathbf D_1\), and applying \(\mathbf D_1\) twice gives \(\mathbf D_2\) \citep{Trefethen2000}, with the chain rule for the rational map of the Heston variance (Appendix~\ref{app:method}). For a function \(h\) of the coordinate, let \([h]=\operatorname{diag}\bigl(h(y^{(0)}),\dots,h(y^{(n)})\bigr)\) be the diagonal matrix of its values at the points. The transform equation~\eqref{eq:method-pde} becomes the linear system \( \partial_\tau\mathbf E =\mathbf M_\Phi\mathbf E\) with
\begin{equation}
 \mathbf M_\Phi=\bigl[\mu_y-\Phi\rho g\nu_y\bigr]\mathbf D_1+\tfrac12\bigl[\nu_y^2\bigr]\mathbf D_2+\tfrac12\Phi(1+\Phi)\bigl[g^2\bigr].
 \label{eq:method-operator}
\end{equation}
The operator does not depend on time, so the system has the exact solution
\begin{equation}
 E(\tau,y_0;\Phi)\approx\boldsymbol\iota_0^{\top}\exp\bigl(\tau\mathbf M_\Phi\bigr)\mathbf 1,
 \label{eq:method-solution}
\end{equation}
where \(\boldsymbol\iota_0^{\top}\) is the interpolation row for the initial coordinate \(y_0\) and \(\mathbf 1\) is the vector of ones. The matrix exponential removes the time-discretisation error of a finite-difference scheme. One eigendecomposition of \(\mathbf M_\Phi\) for each frequency and parameter vector gives the transform at every maturity, and the strike enters only through the log-moneyness \(X^{*}\) in the factor \(e^{-\Phi X^{*}}\) of~\eqref{eq:method-price}. The nonlinear drift of quadratic LogSV is evaluated at the points and is not expanded in powers of volatility.

The step that needs care is the end of the coordinate interval. A truncated interval needs end conditions, and an unsuitable condition leaves an error that a higher degree does not remove. A zero-value or zero-slope condition is unsuitable for a square-root state, because the transform equation degenerates at zero variance and keeps a first-order term there. We therefore use the limiting form of the equation at zero for the Heston variance and zero slope for the Ornstein--Uhlenbeck coordinates of signed Gaussian volatility and exponential OU. For the logarithmic coordinates of the other four specifications we use a continuation that is linear in the level at the lower end and in its reciprocal at the upper end (Appendix~\ref{app:method}). We then verify every reported price against an independent reference.

\subsection{One Fourier integral for calls and puts}

Let \(K\) be the strike of an option with the maturity \(T\), valued at time zero, so that \(\tau=T\) and \(X=\log S_0\). We value the capped payoff \(\min\{e^{\bar\mu(T)+X_T},K\}\) with the Lewis--Lipton formula \citep{Lewis2000,Lipton2001,Lipton2002}, in the form of \citet[Section~5]{SeppRakhmonovLogSV},
\begin{equation}
\begin{split}
 U(\tau,X)&=e^{-\bar r(T)}\,\E^Q\bigl[\min\bigl\{e^{\bar\mu(T)+X_T},K\bigr\}\bigr]\\
 &=\frac{e^{-\bar r(T)}K}{\pi}\operatorname{Re}\int_0^\infty e^{-\Phi X^{*}}\,\frac{E(\tau,y_0;\Phi)}{u^2+\tfrac14}\dd u,
 \qquad \Phi=\mathrm{i}u-\tfrac12,
\end{split}
 \label{eq:method-price}
\end{equation}
where \(X^{*}=\log(S_0/K)+\bar\mu(T)\) is the log-moneyness, the logarithm of the forward price over the strike. Calls and puts have the values
\begin{equation}
 U^{\mathrm{call}}(\tau,S_0,K)=e^{-\bar r(T)+\bar\mu(T)}S_0-U(\tau,X),\qquad
 U^{\mathrm{put}}(\tau,S_0,K)=e^{-\bar r(T)}K-U(\tau,X),
 \label{eq:call-put}
\end{equation}
so one transform per maturity and frequency prices every strike and both option types. The call relation uses \(\E^Q[e^{X_T-X}]=1\). The calibrations of Section~\ref{sec:practice} take the forward price and the discount factor of each maturity from the market data (Section~\ref{sec:empirical-data}), so that no rate or yield is a separate input. The Black inversion divides the model value by the same discount factor, so the implied volatility of the model does not depend on it.

An inverse option on bitcoin is settled in units of the asset and is priced under the measure \(\QS\) \citep{LucicSepp2024}. The density of \(\QS\) with respect to \(Q\) is \(S_T/S_0=e^{X_T-X}\), which shifts the transform variable by one. For an asset without yield, as for bitcoin, the inverse capped payoff \(e^{-\bar\mu(T)-X_T}\min\{e^{\bar\mu(T)+X_T},K\}\) therefore has the value \(\widetilde U(\tau,X)=e^{\bar r(T)-\bar\mu(T)}U(\tau,X)/S_0\) in units of the asset. An inverse call is worth \(1-\widetilde U(\tau,X)\), and an inverse put is worth \(Ke^{-\bar\mu(T)-X}-\widetilde U(\tau,X)\).

\subsection{Accuracy}

Table~\ref{tab:solver-accuracy} reports the accuracy of the method on the \panelFits{} calibrations of Section~\ref{sec:practice}. We report the implied volatilities of the grid on which the optimiser runs, and we reprice each calibrated surface with an independent reference. The reference is the closed-form transform for the Heston, signed Gaussian and 3/2 models \citep{Heston1993,SchobelZhu1999,CarrSun2007} and a finite-difference solution with Richardson extrapolation for the other four (Appendix~\ref{app:reference}). The reported values differ from the references by at most \(0.29\times10^{-4}\) volatility points for six specifications and by at most \(\referenceGapMax\times10^{-4}\) for the 3/2 model, against our tolerance of \(50\times10^{-4}\). The gaps of the 3/2 model are concentrated at its shape floor (Section~\ref{sec:evidence-fits}). Their median is \(5.47\times10^{-4}\) over the \threeHalvesShapeBinds{} fits at the floor, and they are at most \(0.01\times10^{-4}\) over the other six. Section~\ref{sec:mc-validation} adds a check by conditional Monte Carlo, which shares no numerical step with the method. Its implied-volatility gaps to the method have an RMSE of 0.070 to 0.088 points, too large to test the \(10^{-4}\) level, and both methods select the same specification on all \panelSurfaces{} surfaces.

\begin{table}[htbp]\centering\small
\caption{The reported implied volatilities agree with independent references within \(\referenceGapMax\times10^{-4}\) volatility points. Largest gap is the largest absolute difference in implied volatility between the reported values and the independent reference, over all quotes of all calibrations of the specification, in units of \(10^{-4}\) volatility points. The reported values come from the grid on which the optimiser runs, and the reference has its own Fourier inversion. Each specification has one calibration on each of the \panelSurfaces{} option surfaces of Section~\ref{sec:practice}.}\label{tab:solver-accuracy}
\vspace{4pt}
\begin{tabular}{@{}llrr@{}}\toprule
Specification & Independent reference & Fits & Largest gap\\\midrule
Heston & closed-form transform & 38 & $<0.01$\\
Signed Gaussian & closed-form transform & 38 & 0.24\\
Exponential OU & finite differences & 38 & 0.29\\
Linear LogSV & finite differences & 38 & 0.01\\
Quadratic LogSV & finite differences & 38 & 0.10\\
GARCH diffusion & finite differences & 38 & $<0.01$\\
3/2 & closed-form transform & 38 & 10.87\\
\bottomrule\end{tabular}
\end{table}

\citet{BehrensJunikeSchoutens2025} show that the Lewis formula and two other Fourier methods can fail for the gamma of an option in the variance gamma model at realistic parameters. They recommend Fourier methods for prices and finite differences for the Greeks. We use~\eqref{eq:method-price} for prices and implied volatilities only.

\begin{remark}[Admissible domain]
The method does not detect a strict local martingale. At \(\Phi=0\) and \(\Phi=-1\) the potential \(\tfrac12\Phi(1+\Phi)g^2\) in~\eqref{eq:method-pde} vanishes, so the constant \(E=1\) solves the equation for every parameter value. The method therefore returns one at both points, also when the discounted asset is a strict local martingale and \(\E^Q[S_T]<S_0\). The parity relations after~\eqref{eq:method-price} then hold by construction of the method, whatever the parameters. The conditions of Table~\ref{tab:scorecard} have to be imposed on the parameters before pricing, and every calibration of Section~\ref{sec:practice} imposes them.
\end{remark}

\section{Volatility indices and the latent volatility}
\label{sec:observations}

For scalar, time-homogeneous Markov volatility with fixed \(Q\)-parameters and finite expected integrated variance, the continuous diffusive asset model and idealised variance-swap convention give the map
\begin{equation}
 I_t=F_\tau^Q(\sigma_t),\qquad
 F_\tau^Q(s)=\left\{\frac1\tau\int_0^\tau
 \E^Q[\sigma_u^2\mid\sigma_0=s]\dd u\right\}^{1/2}.
 \label{eq:index-map}
\end{equation}
With additional state variables, time-dependent parameters or path dependence, the observation can depend on more than \(\sigma_t\). A market index is also not an exact observation of~\eqref{eq:index-map}, because finite strike coverage, quote conventions, jumps and measurement error require treatment. At-the-money implied volatility is a different option-pricing functional, obtained by pricing an option and inverting its quoting formula.

With fixed pricing parameters, the map \(F\) of~\eqref{eq:index-map} is strictly increasing for every specification with a positive state. Two volatility paths with the same driving Brownian motion and different starting values keep their order. Where \(F\) is differentiable with \(F'>0\), the invariant density of \(I=F(\sigma)\) under \(P\) is
\begin{equation}
 \pi_I(i)=\frac{\pi_\sigma(F^{-1}(i))}{F'(F^{-1}(i))}.
 \label{eq:index-density}
\end{equation}
Its persistence is that of the observable \(F(\sigma)\) and can differ from the persistence of the state \(\sigma\). No general concavity of the map is assumed here.

The distinction also changes volatility beta. Under
\begin{equation}
 \dd\log S_t=\cdots+\sigma_t\dd W_t^{(0)},\qquad
 \dd\sigma_t=\cdots+\sigma_t\bigl(\beta\dd W_t^{(0)}+\varepsilon\dd W_t^{(1)}\bigr),
 \label{eq:beta-loadings}
\end{equation}
It\^o's formula yields
\begin{equation}
 \frac{\dd\langle I,\log S\rangle_t}
      {\dd\langle\log S\rangle_t}
 =\beta F'(\sigma_t).
 \label{eq:index-beta}
\end{equation}
For the dependent variable \(\log I\), the coefficient is \(\beta F'(\sigma_t)/F(\sigma_t)\). Changing pricing parameters or extra state variables introduces further terms. An index slope therefore estimates \(\beta F'(\sigma_t)\) and not \(\beta\). It has the sign of \(\beta\), but it enters~\eqref{eq:quad-martingale} only after division by \(F'(\sigma_t)\), in the units of \(\sigma\), and under the one-factor model in which~\eqref{eq:index-beta} holds.

\section{Evidence from four asset classes}
\label{sec:practice}

\subsection{Data}
\label{sec:empirical-data}
For the Cboe Volatility Index (VIX), the Cboe Gold ETF Volatility Index (GVZ) and the Cboe 20+ Year Treasury Bond ETF Volatility Index (VXTLT) of Figure~\ref{fig:observed-beta} and their reference
assets, we use Bloomberg \texttt{PX\_LAST} closes. The daily histories
run from 1 January 2000, or from the first available close, to 28 October 2026.\footnote{Fetched on 29 October 2026 with the \texttt{bbg-fetch}
package (\url{https://github.com/ArturSepp/BloombergFetch}).
The request, identifiers, adjustment flags and file checksums are recorded in the
replication package. The indices are divided by 100 into decimal annualised price volatility. Bloomberg inputs are licensed and are not redistributed.} The reference
assets are the S\&P~500 index and the GLD and TLT exchange-traded funds (ETFs).
For bitcoin we use BTC DVOL, Deribit's option-based index
targeting 30-day annualised volatility, from 24 March 2021 to 28 October 2026.\footnote{Daily open, high, low and close observations from
\url{https://docs.deribit.com/api-reference/market-data/public-get_volatility_index_data}. 
Native index points are divided by 100. The DVOL observation windows contain weekends,
whereas the Bloomberg series use reported sessions. BTC skews use Deribit quotes from Tardis at 08:00 UTC.}
The SPX, GLD and TLT option quotes are ThetaData end-of-day chains.\footnote{Processed with the \texttt{option-chain-analytics} Python package
(\url{https://github.com/ArturSepp/OptionChainAnalytics}, OCA). SPX options are European. GLD and TLT options are American, and we remove the early-exercise premium from their quotes. We price them by finite differences with lognormal dynamics, the last Treasury curve before the observation date and the TLT distributions as cash amounts, with undeclared ones at the last declared amount. At each strike within 2\% of the forward, we solve for the spot and the volatility that match the midpoints of the call and the put. The median of these spots gives the forward of the expiry. We subtract the American less the European price at the implied volatility of the midpoint from the bid and the ask.}

The model calibrations of Section~\ref{sec:evidence-fits} use a fixed set of \panelSurfaces{} surfaces. Thirty-two come from the quarterly panel of SPX, GLD (options on the SPDR gold ETF), TLT (options on the iShares 20+ year Treasury bond ETF) and BTC options from June 2022 to March 2024, with target expiries of 12, 30, 60 and 90 days and the December 2022 BTC observation dated 5 December. The longest expiry of a surface is 77 to 93 days. Six are single-date surfaces: SPXW (weekly S\&P~500 index options), GLD and TLT on 15 July 2026, TLT on 2 August 2024, and BTC on 29 November 2023 and 4 March 2024. BTC options are inverse contracts, which we price under the stock-numeraire measure with unit discount \citep{LucicSepp2024}.

For calibration we retain out-of-the-money two-sided quotes within 0.15 of the forward in absolute log-moneyness and with a bid--ask spread of at most three volatility points, on at most 25 evenly spaced strikes per expiry plus the strike nearest the forward. We then keep the quotes whose absolute forward Black delta at the midpoint implied volatility exceeds 0.05. This screen leaves \panelQuotesKept{} of \panelQuotesRaw{} quotes and at least six per expiry.

\subsection{Observed leverage signs across assets}
\label{sec:empirical-beta}

At each date~$t$ we estimate the trailing regression
\begin{equation}
	\Delta I_s=a_t+\beta^{I}_t\,x_s+e_{t,s},\qquad s\leq t .
 \label{eq:level-beta-regression}
\end{equation}
Here $s$ and $t$ count trading sessions for US assets and calendar days for DVOL.
The change $\Delta I_s=I_s-I_{s-1}$ is the change in the volatility series between
consecutive closes, in decimal units, and $x_s=\log(S_s/S_{s-1})$ is the log
return of the reference asset over the same interval. The coefficients $a_t$ and $\beta^{I}_t$ minimise
$\sum_s\delta^{\,t-s}(\Delta I_s-a_t-\beta^{I}_t\,x_s)^2$ over the last five spans of observations, with
the decay factor $\delta=1-2/(\text{span}+1)$ and spans of 65 and 260 observations. The
residual is $e_{t,s}$. The intercept $a_t$ absorbs the mean volatility change in the window, and
the slope $\beta^{I}_t$ is the level beta, in decimal volatility per unit of log return. The pointwise
95\% bands use a weighted Newey--West variance of $\beta^{I}_t$ with five lags.
The observed slope $\beta^{I}_t$ is distinct from the latent coefficient $\beta$ in the
condition $C_Q-\beta\geq0$ (Section~\ref{sec:observations}).

\begin{figure}[tbp]\centering
\includegraphics[width=\textwidth,height=.36\textheight,keepaspectratio]{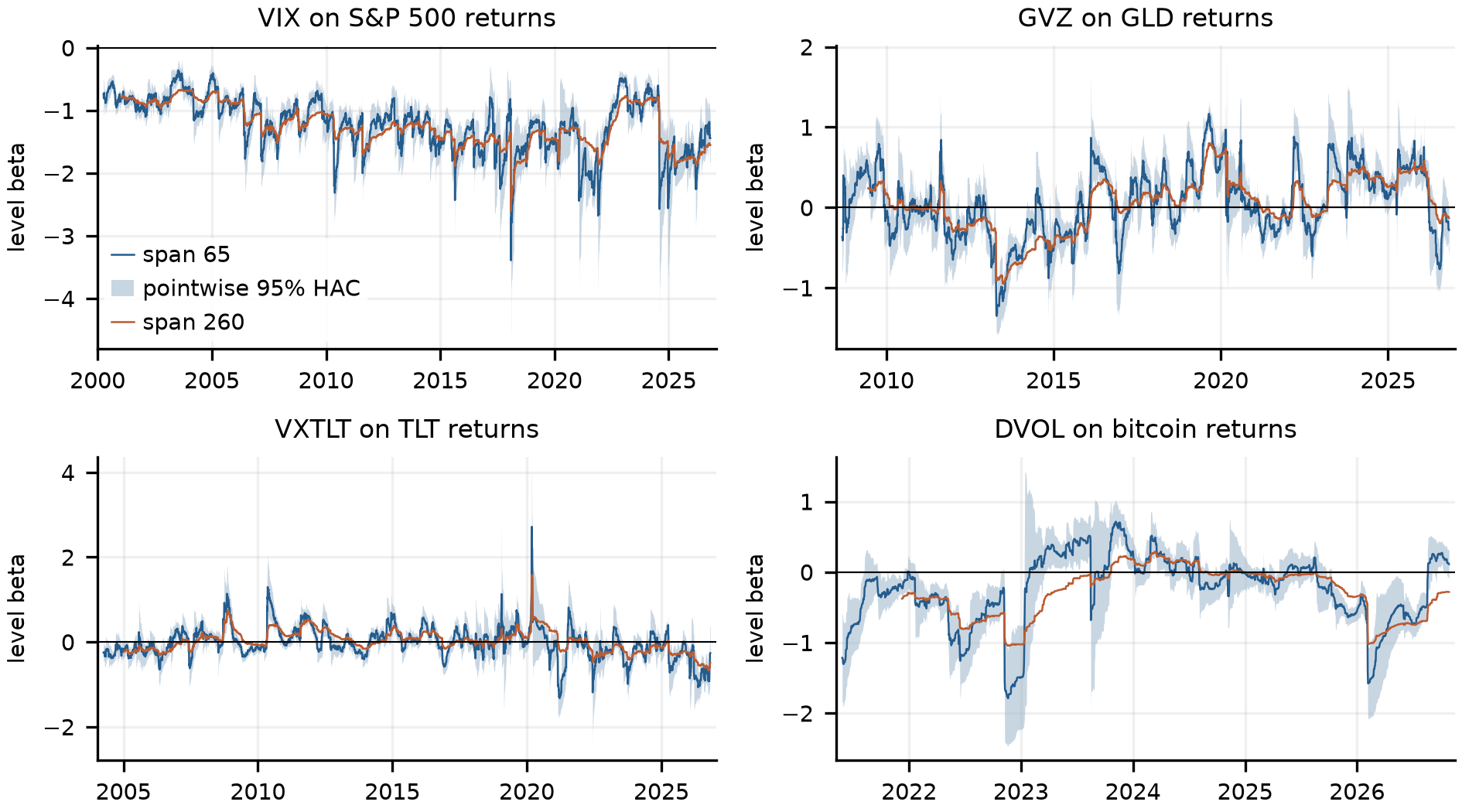}
\caption{The level beta of the S\&P~500 is negative throughout, and the level betas of gold, Treasury bonds and bitcoin take both signs. Observed level-beta paths for the four asset classes: VIX on S\&P~500 returns and GVZ on Gold ETF GLD returns (top), VXTLT on Treasury ETF TLT returns and BTC DVOL on bitcoin returns (bottom). Blue: span 65 with pointwise 95\% Newey--West bands. Orange: span 260. Each panel has its own date range and vertical scale, and the slopes are decimal volatility per log return. At span 65 the band lies above zero on 0.0\%, 31.2\%, 16.1\% and 14.5\% of days and below zero on 100.0\%, 21.3\%, 24.0\% and 42.9\% (VIX, GVZ, VXTLT, BTC DVOL). Bloomberg spans count retained sessions, DVOL spans count calendar days, and DVOL dates label the candle start. Sources: Bloomberg, 2000--2026, and Deribit, 24 March 2021 to 28 October 2026.}\label{fig:observed-beta}\end{figure}

Figure~\ref{fig:observed-beta} shows daily estimates over the full histories.
We compare the sign of \(\beta^{I}_t\) with the sign of the option skew at the month-ends that have a span-65 level beta and four eligible skews. The skew is positive when the call implied volatility exceeds the put implied volatility at all four expiries nearest 12, 30, 60 and 90 days, for the call and the put closest to 0.25 in absolute forward delta. For gold, from January 2016 to October 2026, the beta is positive in 86 of \gldMonths{} months, the skew in 84 and both in 69. In \gldPositive{} of these 69 months the lower end of the pointwise 95\% band for \(\beta^{I}_t\) also exceeds zero. Positive dependence is persistent in gold. From 2023 to 2025 the level beta is positive at all 36 month-ends. Of the 35 months with four eligible skews, 23 also have positive skew, and the lower end of the band exceeds zero in all 23, \gldPositiveTwentyThree{} in 2023, \gldPositiveTwentyFour{} in 2024 and \gldPositiveTwentyFive{} in 2025. For TLT, the beta is positive in 50 of 127 months and both signs in 26, of which eight pass the band test. For BTC, both signs are positive in 7 of 26 months from December 2021 to April 2024, and all seven pass the band test. For SPX, neither the beta nor the skew is positive in any of 111 months. The SPX archive has no quotes or fewer than four eligible expiries at the other 19 of 130 month-ends, and 16 of them fall between August 2020 and December 2021. The BTC archive has no month-end after April 2024. For the other three assets the last observation is 28 October 2026, the end of the sample.

\subsection{Historical dynamics and the speed of mean reversion}
\label{sec:historical}

We estimated the latent spot-volatility dynamics under $P$ for each asset from three daily series: the daily log return of the asset, its volatility index and its realised variance. For SPX, GLD and TLT we used the Chicago Booth Risk Lab's five-minute trade-based realised volatility of SPY, GLD and TLT, respectively.\footnote{\url{https://dachxiu.chicagobooth.edu/}. We squared the annualised series and divided by 252 to obtain daily variance. For the SPXW surface of 15 July 2026 we observe SPX returns and VIX closes on 5,738 sessions from 22 September 2003 to 14 July 2026.} For GLD and TLT we combined cash-adjusted Bloomberg returns with GVZ or VXTLT. The SPX sample starts on 22 September 2003, when the Cboe moved the VIX to S\&P~500 options. The GLD sample starts on 2 January 2009, at the start of the first full year after the launch of GVZ on 1 August 2008. The Bloomberg history of VXTLT starts on 2 January 2004 and holds back-calculated values before the launch of the index on 22 April 2015. Figure~\ref{fig:observed-beta} uses the full history, and we restricted the estimation to the period from the launch. The BTC history starts in March 2021. At 08:00 UTC we aligned the Deribit index return, the sum of 24 squared hourly index returns and the DVOL close for the hour just ended. For each surface we estimated the historical coefficients from the observations through the preceding close, and the first 21 observations only update the filter. Appendix~\ref{app:filter} sets out the filter and the quasi-likelihood.

The calibrations of Section~\ref{sec:evidence-fits} use each model's own historical mean-reversion estimates (Table~\ref{tab:filter-estimates} in Appendix~\ref{app:filter}).
We tested this choice on quadratic LogSV with six free parameters on the \unrestrictedFits{} surfaces, with \(\kappa_1\) in \([0.05,30]\) and \(\kappa_2\) between its martingale floor and 30. The mean RMSE fell from \logsvMeanA{} to \unrestrictedMeanA{} volatility points, and BTC accounted for 55\% of the reduction. A speed ended at a limit on 34 surfaces, and 2 fits had no active limit, against \logsvInterior{} at the historical speeds. The quadratic coefficient \(\kappa_2\) ended at its floor on 24 surfaces, 9 of them at the martingale bound \(\kappa_2=\beta\) of Proposition~\ref{prop:martingale}. The half-life of a small deviation of volatility from \(\theta\), \(365\log2/(\kappa_1+\kappa_2\theta)\) days, was below 15 days on \unrestrictedShortHalfLife{} surfaces and on none at the historical speeds. On 11 surfaces the RMSE changed by less than 0.05 points, although a speed moved by more than a factor of two on 10 of them. We therefore fix the speeds at their historical values and fit the remaining four parameters. This regularisation of a single-surface fit costs 0.17 volatility points of mean RMSE. We do not transform the speeds to the pricing measure, because one surface does not place the premium inside the admissible range. With \(\kappa_1\) and \(\kappa_2\) fixed and \(\theta\) fitted, the fitted pricing drift differs from the historical drift in \(A\) and \(B\) and not in \(C\). At unchanged loadings such a difference is the sum of a deterministic and an inverse kernel of Definition~\ref{def:kernels}. The loadings are refitted as well, so the fitted pricing parameters are not an equivalent change of the historical measure (Section~\ref{sec:evidence-fits}). The option calibrations do not use the index map of Appendix~\ref{app:filter}, which has its own quadratic coefficient \(C_{Q,h}\).

\subsection{Seven specifications under the conditions}
\label{sec:evidence-fits}

We calibrate each of the seven specifications to each surface with four free parameters: the initial state, the level, the return--volatility dependence and the volatility of volatility. Quadratic LogSV keeps \(\kappa_1\) and \(\kappa_2\) at their historical values. The 3/2 model keeps its historical \(a\), and each of the other five specifications keeps its own historical \(\kappa\). Quadratic LogSV therefore takes two numbers from the history, and each of the other six takes one. Every calibration imposes the conditions of Table~\ref{tab:scorecard}.\footnote{For the 3/2 model we also require the stationary shape \(\alpha=2+2c/\nu^2\) to be at least 2.01, which bounds the stationary coefficient of variation of the variance, \((\alpha-2)^{-1/2}\), by 10. The same floor applies to the historical fit and its index map (Appendix~\ref{app:filter}).} With \(e_{ij}\) the model implied volatility less the midpoint \(\sigma^{\mathrm{mid}}_{ij}\) of bid and ask for quote \(j\) of expiry \(i\), the objective is the mean-square error
\begin{equation}
 \mathrm{MSE}(\Theta)=\sum_{i=1}^{4}\sum_{j}w_{ij}\,e_{ij}(\Theta)^2,\qquad \mathrm{RMSE}=100\sqrt{\mathrm{MSE}(\Theta)},
 \label{eq:panel-objective}
\end{equation}
where the weight \(w_{ij}\) is one quarter of the Black vega of the quote divided by the sum of the vegas of its expiry. We report the RMSE in volatility points and the relative RMSE in percent, which replaces \(e_{ij}\) by \(e_{ij}/\sigma^{\mathrm{mid}}_{ij}\) at the same parameters. Appendix~\ref{app:starts} records the search box and the starting points of the calibrations.

\begin{figure}[htbp]\centering
\includegraphics[width=\textwidth]{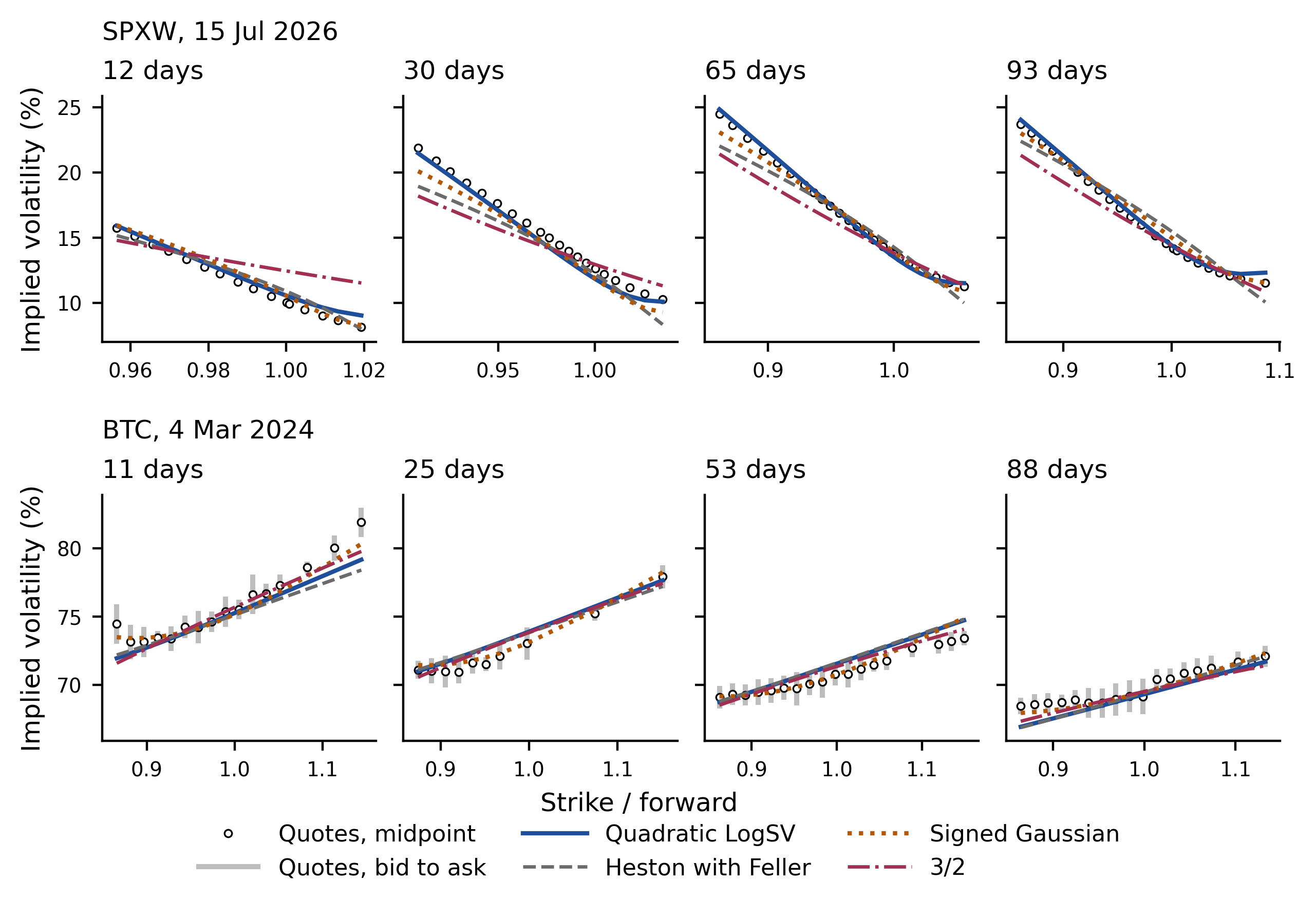}
\caption{Under the Feller condition, Heston misses both ends of the SPXW strike range at 65 and 93 days. Quoted implied volatilities at the midpoint of bid and ask (circles), the range from bid to ask (grey bars) and fitted smiles against strike divided by the forward, for SPXW on 15 July 2026 (top) and BTC on 4 March 2024 (bottom). Each specification uses its historical speed, and Heston is calibrated under the Feller condition.}\label{fig:smiles}\end{figure}

We chose four example surfaces by the sign of the quoted skew before we ran the panel calibrations. Three are single-date surfaces. Earlier fits were available when we selected them. SPXW has negative skew, and the GLD, TLT and BTC surfaces have positive skew at all four expiries. Quadratic LogSV has the lowest RMSE on SPXW (Table~\ref{tab:examples}). It ranks second on GLD and TLT, \gldGapThree{} and 0.01 points behind the 3/2 model, and third on BTC. On TLT it has the lowest relative RMSE. The stationary root-mean-square volatility of the TLT fit is \tltLevelRms\%, against a historical level of \tltLevelHistorical\%. In Figure~\ref{fig:smiles}, the Heston fit under the Feller condition misses both ends of the SPXW strike range at 65 and 93 days. On BTC signed Gaussian volatility is the only plotted fit with a minimum inside the 11-day strike range, but it recovers little of the decline of the quotes from the lowest strike.

\begin{table}[htbp]\centering\small
\caption{The 3/2 model has the lowest RMSE on GLD and TLT, quadratic LogSV on SPXW and signed Gaussian volatility on BTC. Implied-volatility errors of seven specifications on four option surfaces chosen by the sign of the quoted skew. RMSE is the vega-weighted root-mean-square error~\eqref{eq:panel-objective} in volatility points and Rel.\ the relative RMSE in percent, with ranks in parentheses and the lowest value in bold. Heston is calibrated under the Feller condition. Quotes counts the contracts after the delta screen.}\label{tab:examples}
\vspace{4pt}
\setlength{\tabcolsep}{3.2pt}
\begin{tabular}{@{}lrrrrrrrr@{}}\toprule
 & \multicolumn{2}{c}{SPXW, 15 Jul 2026} & \multicolumn{2}{c}{GLD, 28 Mar 2024} & \multicolumn{2}{c}{TLT, 2 Aug 2024} & \multicolumn{2}{c}{BTC, 4 Mar 2024}\\
\cmidrule(lr){2-3} \cmidrule(lr){4-5} \cmidrule(lr){6-7} \cmidrule(lr){8-9}
Specification & RMSE & Rel. & RMSE & Rel. & RMSE & Rel. & RMSE & Rel.\\\midrule
Heston & 0.869 (5) & 6.09 (4) & 1.103 (4) & 6.83 (4) & 1.490 (5) & 7.74 (5) & 0.940 (4) & 1.27 (4)\\
Signed Gaussian & 0.606 (2) & 4.42 (2) & 0.779 (3) & 4.66 (3) & 1.235 (3) & 6.31 (3) & \textbf{0.498} (1) & \textbf{0.67} (1)\\
Exponential OU & 0.641 (3) & 5.38 (3) & 1.879 (5) & 12.25 (5) & 1.431 (4) & 7.47 (4) & 2.024 (5) & 2.70 (5)\\
Linear LogSV & 0.859 (4) & 6.54 (5) & 1.950 (6) & 12.41 (6) & 1.656 (6) & 8.54 (6) & 2.031 (6) & 2.72 (6)\\
Quadratic LogSV & \textbf{0.451} (1) & \textbf{3.77} (1) & 0.610 (2) & 4.04 (2) & 0.793 (2) & \textbf{4.45} (1) & 0.860 (3) & 1.17 (3)\\
GARCH diffusion & 1.318 (6) & 9.34 (6) & 2.021 (7) & 12.69 (7) & 1.729 (7) & 8.88 (7) & 2.033 (7) & 2.72 (7)\\
3/2 & 1.452 (7) & 12.36 (7) & \textbf{0.555} (1) & \textbf{3.93} (1) & \textbf{0.783} (1) & 4.47 (2) & 0.696 (2) & 0.95 (2)\\
\midrule Quotes & \multicolumn{2}{c}{83} & \multicolumn{2}{c}{56} & \multicolumn{2}{c}{76} & \multicolumn{2}{c}{62}\\
\bottomrule\end{tabular}
\end{table}

Table~\ref{tab:panel} summarises the \panelSurfaces{} surfaces. Signed Gaussian volatility has the lowest RMSE on \gaussFirstAll{} surfaces and quadratic LogSV on \logsvFirstAll{}, with mean RMSE of \gaussMeanA{} and \logsvMeanA{} points. Quadratic LogSV has the lower RMSE of the two on \logsvBelowGauss{} surfaces. The standard error of the mean difference is 0.033 points if we treat the surfaces as independent, so the panel does not separate the two means. The first places of signed Gaussian volatility rest on the signed state. With \(\mathcal N\) the standard normal distribution function, the fitted state is negative with stationary probability \(\mathcal N(-\theta\sqrt{2\kappa}/\nu)\), or about \gaussNegMin\% to \gaussNegMax\% on its \gaussFirstAll{} winning surfaces. Among the six specifications with a positive state, quadratic LogSV has the lowest RMSE on \logsvFirstSix{} surfaces, the 3/2 model on 6 and exponential OU on \expouFirstSix{}.

\begin{table}[htbp]\centering\small
\caption{Under the conditions of Table~\ref{tab:scorecard}, quadratic LogSV has the lowest mean RMSE and \logsvInterior{} interior fits at its historical speeds. Mean and median RMSE in volatility points over \panelSurfaces{} surfaces of SPX, GLD, TLT and BTC options, June 2022 to July 2026. The columns seven and six count the surfaces on which a specification has the lowest RMSE among all seven and among the six with a positive state. Interior fits have no active limit. The level floor, the correlation floor and the vol-of-vol cap are limits of the search box (Table~\ref{tab:search-box}). The last column lists the two most frequent binding limits and the number of affected fits. Zero leverage is the bound \(\rho=0\), or \(\beta=0\), of the martingale condition. The last row relaxes the Feller condition for Heston. We count its first places with this row in place of Heston under the condition.}\label{tab:panel}
\vspace{4pt}
\setlength{\tabcolsep}{4pt}
\begin{tabular}{@{}lrrrrrl@{}}\toprule
 & \multicolumn{2}{c}{RMSE} & \multicolumn{2}{c}{Lowest RMSE} & Interior & \\
\cmidrule(lr){2-3}\cmidrule(lr){4-5}
Specification & Mean & Median & seven & six & fits & Limits that bind (fits)\\\midrule
Heston & 0.877 & 0.857 & 0 & 2 & 2 & Feller 36\\
Signed Gaussian & 0.615 & 0.525 & 16 & --- & 17 & level floor 21\\
Exponential OU & 0.812 & 0.568 & 2 & 5 & 23 & zero leverage 14, level floor 3\\
Linear LogSV & 0.981 & 0.863 & 0 & 0 & 1 & moment 36, zero leverage 13\\
Quadratic LogSV & 0.594 & 0.462 & 15 & 24 & 38 & none\\
GARCH diffusion & 1.096 & 0.952 & 1 & 1 & 0 & moment 36, zero leverage 14\\
3/2 & 0.809 & 0.658 & 4 & 6 & 4 & shape floor 32, correlation floor 4\\
\midrule
Heston, no Feller & 0.563 & 0.502 & 11 & 18 & 34 & vol-of-vol cap 3, level floor 1\\
\bottomrule\end{tabular}
\end{table}

Quadratic LogSV has \logsvInterior{} interior fits at its historical speeds, against 2 with free speeds (Section~\ref{sec:historical}). Its martingale margin \(\kappa_2-\beta\) is at least \logsvMarginMin. The moment condition binds in \linearMomentBinds{} calibrations of linear-drift lognormal volatility and in \garchMomentBinds{} of the GARCH diffusion. On the \posSkewSurfaces{} surfaces with positive skew at all four expiries, these two specifications and exponential OU end at zero leverage. Their mean RMSE ranges from \posSkewExpou{} to \posSkewGarch{} points, against \posSkewBest{} for the lowest RMSE among the other four models, averaged across surfaces. Among the six specifications with a positive state, quadratic LogSV has the lowest RMSE on \posSkewLogsvFirstSix{} of these \posSkewSurfaces{} surfaces and the lowest mean RMSE, 0.80 points against 0.88 for the 3/2 model. Signed Gaussian volatility has the lowest RMSE of all seven on 7 of them and a mean RMSE of 0.71 points.

The Feller condition binds in \hestonFellerBinds{} Heston fits, and under the condition quadratic LogSV is below Heston on \logsvBelowHeston{} of the \panelSurfaces{} surfaces. Across the \panelSurfaces{} surfaces the condition raises the RMSE by a median of \fellerCostMedian{} and at most \fellerCostMax{} points. On SPXW the increase accounts for \spxFellerShare\% of the gap between Heston and quadratic LogSV. Without the condition, Heston has the lowest mean RMSE of the seven specifications, \hestonFreeMeanA{} points (last row of Table~\ref{tab:panel}), and quadratic LogSV is below it on \logsvBelowHestonFree{} of the \panelSurfaces{} surfaces. These unconstrained fits violate the condition on \hestonFreeFellerViolations{} surfaces, so that zero is accessible for the variance. We keep the condition because it is the third property of Definition~\ref{def:robust}. The calibration also refits \(\theta\) at a fixed \(\kappa\), which moves the constant \(\kappa\theta\) of the drift, as a premium with an intercept does. Under such a premium the absence of arbitrage requires zero to be inaccessible for the variance under both measures (Section~\ref{sec:framework}).

Bitcoin is the weak case of the positive-state specifications. All \btcLossCount{} RMSE gaps above 0.1 points between quadratic LogSV and the best fit occur on BTC, with a maximum gap of \otherLossMax{} points elsewhere. On the \btcPositiveSurfaces{} BTC surfaces with positive skew, signed Gaussian volatility has the lowest RMSE, and Heston under the Feller condition is below quadratic LogSV on \btcPositiveHestonBelow{}.

For quadratic LogSV, the ratio of fitted to historical total volatility of volatility \(v\) ranges from \loadingRatioMin{} to \loadingRatioMax{} across the \panelSurfaces{} surfaces, with a median of \loadingRatioMedian{}. Table~\ref{tab:parameters} reports the fitted parameters of the four examples, Table~\ref{tab:filter-estimates} their historical estimates and Table~\ref{tab:option-panel-medians} the medians by asset. An equivalent change of measure cannot change the diffusion loadings, and \citet{MadanWang2022} point to this constraint of continuous models. The fitted \(\beta\) is positive on all \posSkewSurfaces{} positive-skew surfaces. It has the sign of the historical \(\beta_P\) on \betaSignAgree{} of the \panelSurfaces{} surfaces, because the historical estimate uses the whole sample and does not follow the regimes of Section~\ref{sec:empirical-beta}.

\begin{table}[htbp]\centering\small
\caption{The fitted loadings of quadratic LogSV exceed the historical ones in absolute value on every example. Parameters of quadratic LogSV fitted to the four example surfaces on the date of each row. The initial state \(\sigma_0\), the level \(\theta\) and the loadings \(\beta\) and \(\varepsilon\) are fitted, and \(\kappa_1\) and \(\kappa_2\) are fixed at the historical estimates of Table~\ref{tab:filter-estimates}. \(\sigma_\infty\) is the stationary root-mean-square volatility of the fitted model, reported in percent in Table~\ref{tab:option-panel-medians}. Sources as in Table~\ref{tab:examples}.}\label{tab:parameters}
\vspace{4pt}
\setlength{\tabcolsep}{3.6pt}
\begin{tabular}{@{}lrrrrrrr@{}}\toprule
Example & $\sigma_0$ & $\theta$ & $\kappa_1$ & $\kappa_2$ & $\beta$ & $\varepsilon$ & $\sigma_\infty$\\\midrule
SPXW, 15 Jul 2026 & 0.095 & 0.205 & 4.20 & 15.09 & $-2.507$ & 3.072 & 0.215\\
GLD, 28 Mar 2024 & 0.152 & 0.079 & 1.22 & 20.98 & 1.229 & 2.443 & 0.074\\
TLT, 2 Aug 2024 & 0.184 & 0.026 & 0.50 & 16.14 & 0.755 & 2.686 & 0.028\\
BTC, 4 Mar 2024 & 0.764 & 0.596 & 2.99 & 4.51 & 0.567 & 1.132 & 0.598\\
\bottomrule\end{tabular}
\end{table}
\begin{table}[htbp]\centering
\caption{The median fitted correlation lies between $-0.98$ and $-0.63$ for SPX and within 0.1 of zero for GLD, TLT and BTC. Median option parameters at each specification's own historical speeds. Initial volatility $\sigma_0$ and stationary root-mean-square volatility $\sigma_\infty=\sqrt{\E^Q[V]}$ in annual percent, shock correlation $\rho$ and diffusion coefficient, $\nu$ or $v$ for the two LogSV specifications, in model units. For the 3/2 model $\sigma_\infty=\sqrt{a/(c+\nu^2/2)}$ at the fitted $c$. A correlation of $-0.98$ is the lower limit of the search box (Table~\ref{tab:search-box}).}\label{tab:option-panel-medians}
\vspace{4pt}
\begingroup\footnotesize
\setlength{\tabcolsep}{1.3pt}
\renewcommand{\arraystretch}{1.04}
\begin{tabular*}{\linewidth}{@{\extracolsep{\fill}}lrrrr@{\hspace{8pt}}rrrr@{\hspace{8pt}}rrrr@{\hspace{8pt}}rrrr@{}}
\toprule
& \multicolumn{4}{c}{SPX (9)} & \multicolumn{4}{c}{GLD (9)}
& \multicolumn{4}{c}{TLT (10)} & \multicolumn{4}{c}{BTC (10)}\\
\cmidrule(lr){2-5}\cmidrule(lr){6-9}\cmidrule(lr){10-13}\cmidrule(lr){14-17}
Specification & $\sigma_0$ & $\sigma_\infty$ & $\rho$ & $\nu,v$ & $\sigma_0$ & $\sigma_\infty$ & $\rho$ & $\nu,v$ & $\sigma_0$ & $\sigma_\infty$ & $\rho$ & $\nu,v$ & $\sigma_0$ & $\sigma_\infty$ & $\rho$ & $\nu,v$\\
\midrule
Heston & 14.9 & 25.5 & $-0.83$ & 0.58 & 15.1 & 21.0 & $0.05$ & 0.49 & 18.2 & 25.3 & $-0.06$ & 0.39 & 61.5 & 68.9 & $-0.02$ & 1.98 \\
Signed Gaussian & 15.1 & 22.7 & $-0.68$ & 0.42 & 15.4 & 18.2 & $0.03$ & 0.40 & 18.4 & 23.1 & $-0.06$ & 0.34 & 62.4 & 69.5 & $0.02$ & 1.88 \\
Exponential OU & 14.8 & 22.4 & $-0.63$ & 2.42 & 15.1 & 12.9 & $0.00$ & 1.92 & 18.6 & 13.8 & $-0.06$ & 1.90 & 59.2 & 74.8 & $0.00$ & 2.79 \\
Linear LogSV & 14.9 & 25.6 & $-0.89$ & 1.85 & 15.7 & 18.7 & $0.00$ & 1.37 & 18.7 & 22.0 & $-0.07$ & 1.01 & 61.1 & 73.4 & $0.00$ & 1.60 \\
Quadratic LogSV & 14.7 & 21.5 & $-0.63$ & 2.94 & 15.2 & 16.2 & $0.03$ & 2.59 & 18.6 & 16.5 & $-0.05$ & 2.13 & 58.3 & 66.3 & $0.02$ & 3.38 \\
GARCH diffusion & 15.2 & 22.9 & $-0.98$ & 2.98 & 15.3 & 19.3 & $0.00$ & 2.02 & 18.6 & 21.4 & $-0.08$ & 1.63 & 61.4 & 71.7 & $0.00$ & 2.28 \\
3/2 & 14.9 & 19.7 & $-0.98$ & 16.76 & 15.1 & 16.1 & $0.04$ & 21.87 & 18.4 & 17.3 & $-0.06$ & 17.87 & 57.7 & 64.9 & $0.02$ & 5.48 \\
\bottomrule
\end{tabular*}
\endgroup
\end{table}
The comparison is in sample and does not establish a forecasting or hedging advantage.

\subsection{Monte Carlo validation}
\label{sec:mc-validation}

This section tests whether the choice of pricing method changes which specification fits best. We hold the parameters of all \panelFits{} calibrations fixed and reprice the same \panelQuotesKept{} contracts under each specification by conditional Monte Carlo (MC) \citep{Willard1997,RomanoTouzi1997}, adapted to all seven specifications and described in Appendix~\ref{app:mc}. This gives 18,550 comparisons with the calibration grid. We retain the four expiries, the delta screen and the vega weights of~\eqref{eq:panel-objective}.

\begin{table}[htbp]\centering\small
\caption{For every specification the root-mean-square price gap between the spectral semi-analytic method and Monte Carlo is below the root-mean-square Monte Carlo standard error. Prices of the two methods at the same fitted parameters. Price gaps and MC standard errors (SE) are in basis points of the contract forward after discounting the premiums. The count gives absolute price gaps above three standard errors. The implied-volatility (IV) gap uses separate Black inversions. The RMSE of the price and IV gaps and the root-mean-square (RMS) SE use the weights in~\eqref{eq:panel-objective} within each surface and equal weights across surfaces. The last two columns average the RMSE of each surface against market midpoints. IV gaps and the RMSE against market are in volatility points.}\label{tab:mc-validation}
\vspace{4pt}
\setlength{\tabcolsep}{5pt}
\begin{tabular}{@{}lrrrrrr@{}}\toprule
 & \multicolumn{2}{c}{Price (bp)} & \multicolumn{1}{c}{Quotes} & \multicolumn{1}{c}{IV gap} & \multicolumn{2}{c}{Mean RMSE against market}\\
\cmidrule(lr){2-3}\cmidrule(lr){4-4}\cmidrule(lr){5-5}\cmidrule(lr){6-7}
Specification & RMSE & RMS SE & \(>3\) SE & RMSE & Spectral & MC\\\midrule
Heston & 0.619 & 0.915 & 0 & 0.070 & 0.877 & 0.873\\
Signed Gaussian & 0.621 & 1.128 & 0 & 0.074 & 0.615 & 0.614\\
Exponential OU & 0.639 & 1.031 & 0 & 0.071 & 0.812 & 0.816\\
Linear LogSV & 0.687 & 0.960 & 0 & 0.077 & 0.981 & 0.984\\
Quadratic LogSV & 0.671 & 0.982 & 0 & 0.072 & 0.594 & 0.601\\
GARCH diffusion & 0.789 & 1.087 & 56 & 0.088 & 1.096 & 1.099\\
3/2 & 0.762 & 1.033 & 38 & 0.082 & 0.809 & 0.819\\
\bottomrule\end{tabular}
\end{table}

For every specification the price RMSE is smaller than the RMS standard error (Table~\ref{tab:mc-validation}). Of the 94 price differences above three standard errors, 56 are for the GARCH diffusion on BTC and 38 for the 3/2 model on GLD, TLT and BTC. We repeat the simulation for all 487 contracts on the eight affected surfaces with four times as many time steps, first with the original seed and then with a second seed. Both runs bring every difference within three standard errors. The table retains the original grid. Contracts share paths, so these counts are descriptive.

The spectral method and MC select the same specification by RMSE, among all seven, on all \panelSurfaces{} surfaces. Both methods give the lowest mean RMSE to quadratic LogSV and the second lowest to signed Gaussian volatility. Among the six specifications with a positive state, quadratic LogSV ranks first on \logsvFirstSix{} surfaces with the spectral method and 23 with MC, and beats Heston under the Feller condition on \logsvBelowHeston{} and 35 surfaces, respectively.

\section{Practical model selection}
\label{sec:selection}

Begin with the contract, its quoting and settlement conventions, the pricing measure and the observable to be fitted. Then apply the relevant admissibility conditions before comparing fit quality and numerical cost. Table~\ref{tab:selection-guide} translates the preceding analysis into application-specific choices. The table is a decision guide within the stated model domains. It does not rank the specifications or assign a single winner to an asset class.

\begin{table}[!ht]\centering\small
\setlength{\tabcolsep}{4pt}
\renewcommand{\arraystretch}{1.15}
\caption{Practical model-selection guide. Sections~\ref{sec:framework}--\ref{sec:method} give the mathematical restrictions and the pricing method. Sections~\ref{sec:observations} and~\ref{sec:practice} give the observation conventions and the calibrations.}\label{tab:selection-guide}
\vspace{4pt}
\begin{tabular}{@{}P{27mm}P{68mm}P{58mm}@{}}
\toprule
Application requirement & Model implication & Required check\\
\midrule
European smile fitting & Impose the conditions of Table~\ref{tab:scorecard} first. Among positive-state specifications, compare quadratic LogSV with Heston under the Feller condition and with the 3/2 model. & Match quotes, forwards, discounts and weights. Report active limits beside the scores (Table~\ref{tab:panel}).\\
\addlinespace
Positive return--volatility dependence & Quadratic LogSV allows \(\beta>0\) with \(C\geq\beta\), Heston allows \(\rho>0\), and the 3/2 condition is \(c-\rho\nu\geq-\nu^2/2\). Exponential OU, linear LogSV and the GARCH diffusion end at zero leverage. & Apply the conditions to the state dynamics. An index slope or a smile skew is not the latent \(\beta\) or \(\rho\) (Section~\ref{sec:observations}).\\
\addlinespace
Numeraire and measure changes & Derive the drift correction of the kernel (Tables~\ref{tab:kernel-closure} and~\ref{tab:numeraires}). In quadratic LogSV each kernel type moves one coefficient, and only the proportional part moves \(C\). & Validate each density on the required horizon. For \(\beta>0\) check \(C_Q\geq\beta\) (Corollary~\ref{cor:kernel-martingale}).\\
\addlinespace
Historical scenarios and option marking & Estimate the latent dynamics under \(P\), and fix the speeds at these estimates in a single-surface calibration. & Report fitted against historical loadings (Tables~\ref{tab:parameters} and~\ref{tab:filter-estimates}). An equivalent change of measure preserves the diffusion loadings.\\
\bottomrule\end{tabular}
\end{table}

\FloatBarrier
\section{Conclusion}
\label{sec:conclusion}

A robust stochastic-volatility model keeps one drift family under every measure change of its application, with a valid density at each step and an asset price that is a true martingale under each pricing measure, also when the return--volatility dependence is positive. Its volatility state is positive, and its variance is stationary under the pricing measure with a finite second moment. We reduce closure to an exponent rule. A Girsanov kernel that is proportional to volatility, deterministic or inversely proportional to volatility adds one monomial to the drift, and a polynomial drift family is closed when it contains that monomial (Propositions~\ref{prop:closure} and~\ref{prop:affine-closure}). Quadratic-drift lognormal volatility is the only one of the seven specifications that is closed under all three kernel types (Table~\ref{tab:kernel-closure}), and each type moves one coefficient of its drift. For an application with proportional and inverse kernels, Heston under the Feller condition and the 3/2 model are robust as well (Table~\ref{tab:scorecard}). A deterministic kernel leaves quadratic LogSV as the only robust specification.

For quadratic LogSV we establish the conditions that calibration and premium estimation reach. The discounted asset is a true martingale on every finite horizon if and only if \(C\geq\beta\) (Proposition~\ref{prop:martingale}). A proportional kernel is valid if and only if \(C_Q\geq0\) (Corollary~\ref{cor:pq}), and an inverse kernel is valid if and only if the constant coefficient stays nonnegative (Appendix~\ref{app:inverse}). Across pricing measures, deterministic and inverse kernels preserve the martingale property and its failure, and a proportional kernel changes it only when it moves \(C\) across \(\beta\) (Corollary~\ref{cor:kernel-martingale}). If the physical coefficient \(C_P\) is below \(\beta\), the asset price is a true martingale only when the proportional part of the premium raises \(C\) to at least \(\beta\). In our option calibrations the bound \(C\geq\beta\) is inactive at the historical speeds and binds on 9 of \panelSurfaces{} surfaces when the speeds are free.

One method prices the seven specifications. The transform of the log return solves a linear equation in a volatility coordinate, Chebyshev collocation discretises the coordinate, and a matrix exponential integrates time exactly. The calibrated prices agree with independent references within \(\referenceGapMax\times10^{-4}\) volatility points (Table~\ref{tab:solver-accuracy}). The method cannot detect a strict local martingale, so the admissibility conditions have to be imposed on the parameters.

On \panelSurfaces{} option surfaces of four asset classes, limits bind in most calibrations of five specifications, while quadratic LogSV has interior parameters on all \panelSurfaces{} surfaces at its historical speeds (Table~\ref{tab:panel}). The advantage of quadratic LogSV is that it accommodates the volatility of volatility that option smiles require while its stationary moments stay finite, because all real moments of its stationary law exist for any volatility of volatility when \(A,C>0\)~\eqref{eq:gig-moments}. Signed Gaussian volatility has the lowest RMSE on \gaussFirstAll{} surfaces, through a state that is negative with stationary probability of \gaussNegMin\% to \gaussNegMax\%. Among the specifications with a positive state, quadratic LogSV has the lowest RMSE on \logsvFirstSix{} surfaces.

The main limitation is in the loadings. Closure links the drifts of the physical and the pricing measure and the drifts under different numeraires, and every equivalent change of measure leaves the loadings unchanged. The fitted volatility of volatility of quadratic LogSV has a median of \loadingRatioMedian{} times the historical estimate, and within a one-factor diffusion a risk premium cannot explain this ratio. 

Our conclusions cover one-factor Markov diffusions whose asset volatility does not depend on the price level. Jumps and further volatility factors could explain the ratio of the loadings. They are left for future research, as are rough and path-dependent volatility.

\clearpage
\appendix
\section{Notation}
\label{app:notation}

Table~\ref{tab:notation} collects the notation that is shared across sections. Symbols that do not appear in it are local to the subsection that defines them.

\begin{table}[!ht]\centering\small
\caption{Notation and abbreviations shared across sections.}\label{tab:notation}
\vspace{4pt}
\renewcommand{\arraystretch}{1.15}
\begin{tabular}{@{}P{36mm}P{116mm}@{}}\toprule
Symbol or abbreviation & Meaning\\\midrule
\(P\), \(Q\), \(\QS\), \(Q^N\) & Physical measure, pricing measure with the money-market numeraire, stock-numeraire measure, and the measure of a generic kernel\\
\(W^{(0)}\), \(W^{(1)}\) & Independent Brownian motions, of which \(W^{(0)}\) drives the asset return\\
\(\sigma\), \(V\), \(Y\) & Positive volatility state, variance state, and a signed or logarithmic state as stated\\
\(A\), \(B\), \(C\) & Coefficients of the drift \(A+B\sigma-C\sigma^2\) in~\eqref{eq:quad-vol}, with a subscript \(P\), \(Q\), \(S\) or \(N\) for the measure\\
\(\kappa_1\), \(\kappa_2\), \(\theta\) & Factor parametrisation~\eqref{eq:polynomial-map} of the same drift\\
\(\beta\), \(\varepsilon\), \(v\), \(\rho\) & Volatility loadings on \(W^{(0)}\) and \(W^{(1)}\), total volatility of volatility and correlation, linked by~\eqref{eq:loading-bridge}\\
\(\lambda_i\), \(\ell_i\) & Risk prices in~\eqref{eq:density} and their proportional coefficients in \(\lambda_i=\ell_i\sigma\)\\
\(\varphi=(\varphi_0,\varphi_1)\), \(h_i\), \(c_i\), \(k_i\) & Girsanov kernel on \((W^{(0)},W^{(1)})\), with \(\varphi_i=-\lambda_i\), and the coefficients of its proportional, deterministic and inverse types (Definition~\ref{def:kernels}). The affine kernel is~\eqref{eq:affine-kernel}\\
\(\gamma\), \(r\), \(p_j\) & Noise exponent, correction exponent of a proportional kernel (Definition~\ref{def:correction-exponents}) and drift exponents in Section~\ref{sec:framework}. Deterministic and inverse kernels have the correction exponents \(\gamma\) and \(2\gamma-r\).\\
\(q\), \(b\), \(\eta\), \(k\) & The parameters \(2A/v^2\), \(2C/v^2\) and \(2B/v^2-1\) of the stationary law~\eqref{eq:gig}, and the order \(k\) of its moments~\eqref{eq:gig-moments}\\
\(I_t\), \(F_\tau\) & Volatility index, and the map~\eqref{eq:index-map} from the state to an index of tenor \(\tau\)\\
\(y\), \(g\), \(\mu_y\), \(\nu_y\) & Volatility coordinate of Section~\ref{sec:method}, asset volatility \(g(y)\), and the drift and diffusion of the coordinate\\
\(X\), \(\bar r(T)\), \(\bar\mu(T)\) & Zero-drift log-price of~\eqref{eq:method-sde}, and the risk-free rate and the risk-neutral drift integrated to the maturity \(T\)\\
\(\Phi\), \(G\), \(E\) & Transform variable, moment generating function of the log-price and transform of the log return~\eqref{eq:method-transform}\\
\(U\), \(K\), \(X^{*}\) & Value of the capped payoff~\eqref{eq:method-price}, strike and log-moneyness\\
\(n\), \(\mathbf M_\Phi\) & Polynomial degree and collocation operator~\eqref{eq:method-operator}\\
LogSV & Lognormal stochastic volatility, with linear or quadratic drift as stated\\
GIG, IG & Generalised inverse Gaussian law and inverse-Gamma law\\
OU, CIR & Ornstein--Uhlenbeck and Cox--Ingersoll--Ross processes\\
IV & Implied volatility\\
MSE, RMSE & Mean-square error and root-mean-square error, with the weights of~\eqref{eq:panel-objective}\\
\bottomrule\end{tabular}
\end{table}
\FloatBarrier

\section{Boundary proof for quadratic-drift lognormal volatility}
\label{app:proof}

\subsection{Positive solutions and explosion at infinity}

Consider, up to its lifetime, the auxiliary scalar diffusion
\begin{equation}
 \dd \tilde\sigma_t=(A+B\tilde\sigma_t-D\tilde\sigma_t^2)\dd t+v\tilde\sigma_t\dd W_t,\qquad
 \tilde\sigma_0>0,\quad A\geq0,\quad v>0.
 \label{eq:auxiliary}
\end{equation}
The coefficients are locally Lipschitz on \((0,\infty)\). Zero cannot be reached in finite time. Indeed, on \(0<\tilde\sigma_t\leq1\), the logarithmic drift satisfies
\begin{equation}
 \frac{A}{\tilde\sigma_t}+B-D\tilde\sigma_t-\frac{v^2}{2}
 \geq B-\max(D,0)-\frac{v^2}{2}.
 \label{eq:proof-log-drift-bound}
\end{equation}
A localised logarithmic argument, using boundedness of a Brownian path on a compact time interval, excludes convergence to minus infinity at a finite lower-boundary hitting time. This also covers \(A=0\).

Write \(\eta=2B/v^2-1\), as in Section~\ref{sec:quadratic}. Up to a positive multiplicative constant, the scale and speed densities are
\begin{equation}
 s_D'(x)=x^{-\eta-1}\exp\left(\frac{2A}{v^2x}+\frac{2Dx}{v^2}\right),
 \qquad
 m_D(x)=\frac{2}{v^2x^2s_D'(x)}.
 \label{eq:scale-speed}
\end{equation}
If \(D>0\), the scale function satisfies \(s_D(\infty)=\infty\), so infinity is inaccessible. If \(D=0\), the same holds when \(\eta\leq0\). When \(D=0,\eta>0\),
\begin{equation}
 [s_D(\infty)-s_D(x)]m_D(x)
 \sim\frac{2}{v^2\eta x},\qquad x\to\infty.
 \label{eq:explosion-test-positive}
\end{equation}
The integral diverges, so Feller's boundary test again excludes explosion. Therefore \(D\geq0\) gives a unique positive global strong solution. Applying this with \(D=C\) proves the regularity assertion in Proposition~\ref{prop:martingale}.

If \(D<0\), then \(s_D(\infty)<\infty\) and
\begin{equation}
 [s_D(\infty)-s_D(x)]m_D(x)
 \sim\frac{1}{(-D)x^2},\qquad x\to\infty.
 \label{eq:explosion-test-negative}
\end{equation}
Its finite integral makes infinity accessible.

Explosion has positive probability before every \(T>0\). To see the time-horizon statement directly, put \(d=-D>0\) and \(\tilde Y=1/\tilde\sigma\). Until \(\tilde Y\) reaches zero,
\begin{equation}
 \dd\tilde Y_t=[-d+(v^2-B)\tilde Y_t-A\tilde Y_t^2]\dd t-v\tilde Y_t\dd W_t.
 \label{eq:inverse-volatility}
\end{equation}
By one-dimensional comparison, \(\tilde Y\) is bounded above, up to the relevant zero hitting times, by
\begin{equation}
 \dd\tilde U_t=[-d+(v^2-B)\tilde U_t]\dd t-v\tilde U_t\dd W_t,\qquad \tilde U_0=\tilde Y_0.
 \label{eq:inverse-comparison}
\end{equation}
With \(H_t=\exp((v^2/2-B)t-vW_t)\), the latter solution is
\begin{equation}
 \tilde U_t=H_t\left(\tilde Y_0-d\int_0^tH_u^{-1}\dd u\right).
 \label{eq:inverse-comparison-solution}
\end{equation}
Brownian motion has full support on continuous paths over \([0,T]\), so the integral \(\int_0^TH_u^{-1}\dd u\) has unbounded support for every \(T>0\). Thus \(\tilde U\), and hence \(\tilde Y\), reaches zero before \(T\) with positive probability.

\subsection{Stopped densities and loss of mass}

The difficult step is the passage from the boundary classification above to a statement about \(\E^Q[S_T]\). The stock-numeraire measure cannot be assumed, because its existence is what is being decided, so the density is stopped at the volatility level \(n\), where Novikov's condition holds, and the global statement is recovered as a limit in \(n\) through the explosion time of the auxiliary diffusion.

Set \(M_t=S_t/S_0\) and \(\tau_n=\inf\{t:\sigma_t\geq n\}\), with \(n>\sigma_0\). The stopped exponential \(M_{t\wedge\tau_n}\) is a true martingale by Novikov's condition. Under its finite-horizon density, stopped volatility has drift
\begin{equation}
 A+B\sigma-(C-\beta)\sigma^2.
 \label{eq:stopped-drift}
\end{equation}
Uniqueness in law up to exit identifies these stopped dynamics with the auxiliary diffusion~\eqref{eq:auxiliary} for \(D=C-\beta\).

Let \(\widetilde{\PP}\) denote the law of that auxiliary diffusion, \(\widetilde\tau_n\) its upper hitting times, and \(\zeta\) its explosion time. Nonexplosion of the original volatility and monotone convergence yield
\begin{align*}
 \E^Q[M_T]
 &=\lim_{n\to\infty}\E^Q[M_T\ind_{\{\tau_n>T\}}]\\
 &=\lim_{n\to\infty}\widetilde{\PP}(\widetilde\tau_n>T)
 =\widetilde{\PP}(\zeta>T).
\end{align*}
No global stock-numeraire measure has been assumed in this argument. The boundary calculation shows that the last probability is one for every finite \(T\) exactly when \(C-\beta\geq0\). A nonnegative local martingale with constant expectations is a true martingale. If \(C-\beta<0\), the positive explosion probability established above gives the strict expectation defect for every \(T>0\).

\subsection{Inverse kernels and the lower boundary}
\label{app:inverse}

Let volatility satisfy~\eqref{eq:quad-vol} with \(A,C\geq0\), and let the kernel be \(\varphi_i=k_i/\sigma\) with constants \(k_0,k_1\). Put \(A_N=A+\beta k_0+\varepsilon k_1\). The kernel is unbounded near zero volatility, so we stop its density at \(\underline\tau_n=\inf\{t:\sigma_t\leq1/n\}\), with \(n>1/\sigma_0\). The stopped kernel is bounded, and Novikov's condition holds. Under the stopped density, volatility has the drift \(A_N+B\sigma-C\sigma^2\) up to \(\underline\tau_n\). These are the dynamics of the auxiliary diffusion~\eqref{eq:auxiliary} with \(A_N\), now of either sign, in place of \(A\) and \(D=C\). Volatility does not reach zero under the original measure, so \(\underline\tau_n\to\infty\). The passage to the limit of the preceding subsection then gives the expectation of the density as \(\widetilde{\PP}(\zeta_0>T)\), where \(\zeta_0\) is the first time at which the auxiliary diffusion reaches zero.

If \(A_N\geq0\), the first subsection shows that the auxiliary diffusion does not reach zero and does not explode, so the expectation is one. If \(A_N<0\), the auxiliary diffusion is bounded above, until it reaches zero, by the solution of the linear equation
\begin{equation}
 \dd\tilde U_t=(A_N+B\tilde U_t)\dd t+v\tilde U_t\dd W_t,\qquad \tilde U_0=\sigma_0,
 \label{eq:lower-comparison}
\end{equation}
because \(C\geq0\). With \(H_t=\exp((B-v^2/2)t+vW_t)\), this solution is
\begin{equation}
 \tilde U_t=H_t\left(\sigma_0+A_N\int_0^tH_u^{-1}\dd u\right).
 \label{eq:lower-comparison-solution}
\end{equation}
The integral \(\int_0^TH_u^{-1}\dd u\) has unbounded support for every \(T>0\). Thus \(\tilde U\), and with it the auxiliary diffusion, reaches zero before \(T\) with positive probability, and the expectation of the density is below one. The inverse kernel with constant \(k_i\) is therefore valid on every finite horizon if and only if \(A_N\geq0\).

\section{Derivations for the spectral method}
\label{app:method}

\subsection{The transform equation}
Under~\eqref{eq:method-sde}, the generator of \((X,y)\) is
\begin{equation}
 \mathcal L=\tfrac12g^2(\partial_{XX}-\partial_X)+\rho g\nu_y\,\partial_{Xy}+\mu_y\,\partial_y+\tfrac12\nu_y^2\,\partial_{yy}.
 \label{eq:generator}
\end{equation}
The coefficients do not depend on \(X\), so the moment generating function~\eqref{eq:method-transform} has the form \(e^{-\Phi X}E(\tau,y;\Phi)\). We apply \(\partial_\tau-\mathcal L\) to this product and divide by the exponential, which gives~\eqref{eq:method-pde}. The mixed derivative contributes \(-\Phi\rho g\nu_y\,\partial_yE\), and the terms in \(X\) alone contribute \(\tfrac12\Phi(1+\Phi)g^2E\). When \(S_t=e^{X_t}\) is a true martingale and \(-1\leq\operatorname{Re}\Phi\leq0\), Jensen's inequality gives \(|E|\leq\E^Q\bigl[e^{-\operatorname{Re}\Phi\,(X_\tau-X)}\bigr]\leq1\).

\subsection{Time integration}
With the eigendecomposition \(\mathbf M_\Phi=\mathbf R\boldsymbol\Lambda\mathbf R^{-1}\), the solution~\eqref{eq:method-solution} is
\begin{equation}
 E(\tau_i,y_0;\Phi)\approx\sum_{j}\bigl(\boldsymbol\iota_0^{\top}\mathbf R\bigr)_j\bigl(\mathbf R^{-1}\mathbf 1\bigr)_j\,e^{\tau_i(\boldsymbol\Lambda)_{jj}},
 \label{eq:eigen-solution}
\end{equation}
so that only the scalar exponentials change with the time to maturity \(\tau_i\). The decomposition costs \(O(n^3)\) operations per frequency. The implementation checks that the coefficients of this sum add up to one, that no eigenvalue has a positive real part beyond rounding, and that \(|E|\leq1\). When a check fails, it evaluates the matrix exponential by scaling and squaring.

\subsection{End conditions}
For the Heston variance we use a rational map that places \(V=0\) at one end of \([-1,1]\) and a variance cap at the other. At zero we keep the limiting row \(\partial_\tau E=\kappa\theta\,\partial_VE\) of~\eqref{eq:method-pde}, also when \(2\kappa\theta<\nu^2\), and at the cap we set \(\partial_{VV}E=0\). For signed Gaussian volatility and exponential OU we set \(\partial_yE=0\) at both ends. The half-width of their interval is the distance from the initial state to the stationary mean plus eight stationary standard deviations. For the logarithmic coordinates of the two LogSV specifications, the GARCH diffusion and the 3/2 model we continue the transform as a constant plus a term that is linear in the level at the lower end and in its reciprocal at the upper end. These continuations give \(\partial_{yy}E=\partial_yE\) at the lower end and \(\partial_{yy}E=-\partial_yE\) at the upper end. The calibrations of Section~\ref{sec:evidence-fits} use degrees \(n\) between 80 and 98. The half-width of the logarithmic coordinate is 4 for linear LogSV, between 2.6 and 4.5 for quadratic LogSV, 5 or 6 for the GARCH diffusion and between 6 and 9 for the 3/2 model. For exponential OU the half-width is capped at 6, and the variance cap of Heston is the larger of \(5V_0\) and \(5\theta+8\nu^2/\kappa\).

The point sets of signed Gaussian volatility and of the Heston variance depend on the frequency. At a large Fourier variable \(u\), the term \(\tfrac12\Phi(1+\Phi)g^2\) of~\eqref{eq:method-pde} confines the transform to a layer near zero volatility. The width of this layer is of order \(\sqrt{\nu/u}\) for signed Gaussian volatility and of order \(\max\{\nu/u,\,2\kappa/(1+u^2)\}\) for the Heston variance. We group the frequencies into bands on a doubling scale and build one point set for each band. For signed Gaussian volatility we multiply the half-width of the interval by \(\min\{1,s/w\}\), where \(w\) is the half-width of the preceding paragraph and \(s=|Y_0|+8\sqrt{\nu/u}+2\kappa|\theta|/(\nu u)\), with \(u\) replaced by the largest power of two that does not exceed \(\max\{1,u\}\). For the Heston variance the rational map is \(V=\chi\bar V(1+z)/(1-z+2\chi)\) for \(z\in[-1,1]\), where \(\bar V\) is the variance cap. Its parameter starts at \(\chi=\tfrac14\) and halves each time the number of layer widths in \([0,\bar V]\) doubles beyond \(4n\), which moves the points towards \(V=0\). The other five specifications use one point set for all frequencies.

\subsection{Quadrature}
We evaluate~\eqref{eq:method-price} by Gauss--Legendre quadrature on eight panels in \(u\), with the edges 0, 1, 4, 16, 64, 256, 512, 1024 and 2048. The calibration uses 44 points per panel. All strikes of a maturity share the rule.

\subsection{Search box and calibration starts}
\label{app:starts}

Table~\ref{tab:search-box} gives the search box of the calibrations of Section~\ref{sec:evidence-fits}. The conditions of Table~\ref{tab:scorecard} apply inside the box. The initial volatility is searched between 2.5\% and 80\%, with an upper limit of 150\% on the eight quarterly BTC surfaces. For Heston the search is in the initial variance, between 0.0004 and 0.5, with an upper limit of 2.25 on these eight surfaces and of 0.64 on 4 March 2024. The Heston fits without the Feller condition use the same box.

\begin{table}[htbp]\centering\small
\caption{One search box for each specification applies to all \panelSurfaces{} surfaces, except for the volatility of volatility of the 3/2 model and the initial volatility on BTC. The level is \(\sqrt\theta\) for Heston and the GARCH diffusion, \(\theta\) for signed Gaussian volatility and the two LogSV specifications, \(e^{m}\) for exponential OU and \(\sqrt{a/c}\) for the 3/2 model, in annual percent. Dependence is \(\rho\), or \(\beta\) for the two LogSV specifications. An upper limit of zero is the martingale condition of Table~\ref{tab:scorecard}, and for quadratic LogSV \(\beta\leq\kappa_2\) applies as well. Volatility of volatility is \(\nu\), or \(\varepsilon\) for the two LogSV specifications, and its upper limit for the 3/2 model varies with the surface.}\label{tab:search-box}
\vspace{4pt}
\begin{tabular}{@{}lccc@{}}\toprule
Specification & Level (\%) & Dependence & Volatility of volatility\\\midrule
Heston & 2 to 100 & \(-0.98\) to 0.8 & 0.03 to 5\\
Signed Gaussian & 1 to 100 & \(-0.98\) to 0.8 & 0.01 to 5\\
Exponential OU & 1 to 100 & \(-0.98\) to 0 & 0.2 to 5\\
Linear LogSV & 1 to 100 & \(-3\) to 0 & 0.2 to 5\\
Quadratic LogSV & 1 to 100 & \(-3\) to 3 & 0.2 to 5\\
GARCH diffusion & 1 to 100 & \(-0.98\) to 0 & 0.4 to 12\\
3/2 & at least 1 & \(-0.98\) to 0.8 & 0.4 to 65--84, BTC 0.4 to 16--19\\
\bottomrule\end{tabular}
\end{table}

For each of the \panelFitsNew{} fits we initialise the state from the shortest-expiry quote nearest the forward and reverse the sign of the dependence parameter for a second start where both signs are admissible. We retain the fit with the lower error. Where the starts differ, their final RMSE values agree within 0.01 volatility points.

\subsection{Independent references}
\label{app:reference}

The references of Table~\ref{tab:solver-accuracy} share only the transform equation~\eqref{eq:method-pde} and the pricing formula~\eqref{eq:method-price} with the method. For the Heston, signed Gaussian and 3/2 models the reference transform is the closed-form solution \citep{Heston1993,SchobelZhu1999,CarrSun2007}. For exponential OU, the two LogSV specifications and the GARCH diffusion we solve~\eqref{eq:method-pde} by finite differences in the state itself, volatility for the first three and variance for the GARCH diffusion. The mesh is uniform in the logarithm of the state. It spans \(e^{-7}\) to \(e^{8}\) times the initial volatility, or \(e^{-6}\) to \(e^{14}\) times the initial variance, and the initial state is a mesh node. The second derivative and the drift use three-point central differences on this mesh. Where a central drift term would make an off-diagonal coefficient negative in its real part, we add the smallest artificial diffusion that restores a nonnegative coefficient. At both ends we impose a zero first derivative. Time stepping is Crank--Nicolson, started with two implicit Euler half-steps.

We solve on two meshes, with 900 space intervals and 144 time steps and with 1800 and 288, and take the Richardson combination \((4P_{\mathrm{fine}}-P_{\mathrm{coarse}})/3\) of the prices. Central differences and Crank--Nicolson are both of second order, so the combination removes their leading error wherever the artificial diffusion is inactive. The reference prices use their own inversion of~\eqref{eq:method-price}, with a Black control variate at 20\% volatility on the eight panels of the quadrature above. The inversion uses 48 Gauss--Legendre points per panel for the finite-difference transforms and 72 for the closed-form transforms, against 44 in the method. The implementation is \path{replication/one_factor_sv/validation.py}.

\section{Filter likelihood for the historical dynamics}
\label{app:filter}

This appendix sets out the estimation of Section~\ref{sec:historical}. It derives the measurement equation for realised variance and constructs the quasi-likelihood. Session~\(t\) is the interval \([t-1,t]\) of length \(\Delta t=1/252\), or \(1/365\) for BTC, and \(x_t\) is the log return over it.\footnote{Function \texttt{filter\_path} of \path{historical_filter_all_models_20261220/filter_models.py} in the replication package, run with the 21-observation warm-up by \path{warmup_21_20261221/history.py}. The 3/2 estimates come from \path{direct_c}.}

\subsection{The measurement equation for realised variance}

\paragraph{Step 1: integrated variance.}
Under~\eqref{eq:physical-price} the quadratic variation of \(\log S\) over session~\(t\) is the integrated variance \(\int_{t-1}^{t}\sigma_u^2\dd u\). The drift \(\alpha_t\) does not contribute to it.

\paragraph{Step 2: realised variance.}
Five-minute realised variance sums the squared log returns over the five-minute intervals of the trading hours of session~\(t\). As the interval shrinks, the sum converges to the part of the integrated variance that accrues during trading hours. The overnight move is missing from it. We therefore write
\begin{equation}
 \log\mathrm{RV}_t=\log c_R+\log\int_{t-1}^{t}\sigma_u^2\dd u+\psi_t ,
 \label{eq:rv-log-integrated}
\end{equation}
where \(c_R\) is the share of daily variance that accrues during trading hours and \(\psi_t\) is the logarithmic error. The error collects the sampling error of the five-minute sum, the remaining microstructure noise and the variation of the trading-hours share from day to day. For BTC the realised variance is the sum of 24 squared hourly returns, which covers the whole day, so that \(c_R\) is close to one.

\paragraph{Step 3: the value at the start of the session.}
We write the integrated variance as its value at the start of the session times a factor,
\begin{equation}
 \int_{t-1}^{t}\sigma_u^2\dd u=\Gamma_t\,\sigma_{t-1}^2\,\Delta t,\qquad
 \Gamma_t=\frac{1}{\Delta t}\int_{t-1}^{t}\frac{\sigma_u^2}{\sigma_{t-1}^2}\dd u .
 \label{eq:rv-session-factor}
\end{equation}
The second equation defines \(\Gamma_t\), so the first holds exactly. Under~\eqref{eq:quad-vol} the logarithm of volatility has the instantaneous variance \(v^2=\beta^2+\varepsilon^2\). Its change over one session has a standard deviation of about \(v\sqrt{\Delta t}\), so \(\Gamma_t\) stays close to one. The filter uses the same value \(\sigma_{t-1}^2\Delta t\) as the conditional variance of the return \(x_t\).

\paragraph{Step 4: logarithms.}
Substituting Step~3 into Step~2 gives
\begin{equation}
 \log\mathrm{RV}_t=2\log\sigma_{t-1}+\log\Delta t+\log c_R+\psi_t+\log\Gamma_t .
 \label{eq:rv-log-start}
\end{equation}
We set \(a_R=\log c_R+\E[\psi_t+\log\Gamma_t]\) and \(u_t=\psi_t+\log\Gamma_t-\E[\psi_t+\log\Gamma_t]\), which gives the measurement equation
\begin{equation}
 \log\mathrm{RV}_t=2\log\sigma_{t-1}+\log\Delta t+a_R+u_t,\qquad \E[u_t]=0.
 \label{eq:rv-measurement}
\end{equation}
Up to this point the equation is an identity. We assume that \(c_R\) and the mean of \(\psi_t+\log\Gamma_t\) are constant, so that \(a_R\) is one parameter. We also assume that \(u_t\) is Gaussian with a constant scale \(s_R\) and, given \(\sigma_{t-1}\), independent of the return and of the index error. The factor \(\Gamma_t\) moves with the return shock through the loading \(\beta\), so the independence holds only approximately.

\subsection{The approximate filter likelihood}

Under~\(P\), It\^o's formula applied to~\eqref{eq:quad-vol} with the physical coefficients gives
\begin{equation}
 \dd\log\sigma_t=\Bigl(\frac{A}{\sigma_t}+B-C_P\sigma_t-\frac{v^2}{2}\Bigr)\dd t+\beta\dd W_t^{(0),P}+\varepsilon\dd W_t^{(1),P}.
 \label{eq:filter-ito}
\end{equation}
We replace the drift of the log price by the sample mean \(\bar x\) of the returns and write the demeaned return as \(x_t-\bar x=\sigma_{t-1}\Delta W_t^{(0),P}\). The return then identifies the common shock, and the Euler step over session~\(t\) is
\begin{equation}
 \log\sigma_t=\log\sigma_{t-1}+\Bigl(\frac{A}{\sigma_{t-1}}+B-C_P\sigma_{t-1}-\frac{v^2}{2}\Bigr)\Delta t+\beta\,\frac{x_t-\bar x}{\sigma_{t-1}}+\varepsilon\,\Delta W_t^{(1),P}.
 \label{eq:filter-step}
\end{equation}

The filter approximates the law of \(\log\sigma_{t-1}\), given the observations through session \(t-1\), by the Gaussian law \(N(\hat\mu_{t-1},\hat\varsigma_{t-1}^2)\). We write \(\hat\E_{t-1}\) for expectations under this law and evaluate them by Gauss--Hermite quadrature with seven nodes. The filter starts from \(\hat\mu_0=\log\theta\) and \(\hat\varsigma_0=0.35\). We write \(N(\,\cdot\,;\text{mean},\text{variance})\) for the Gaussian density. Session~\(t\) updates the law in three stages.

\paragraph{Stage 1: return and realised variance.}
The return and the realised variance of session~\(t\) depend on \(\sigma_{t-1}\). Their joint predictive density is
\begin{equation}
 f_t^{(1)}=\hat\E_{t-1}\Bigl[N\bigl(x_t-\bar x;\,0,\,\sigma_{t-1}^2\Delta t\bigr)\,N\bigl(\log\mathrm{RV}_t;\,2\log\sigma_{t-1}+\log\Delta t+a_R,\,s_R^2\bigr)\Bigr].
 \label{eq:filter-return-density}
\end{equation}
On sessions without realised variance the second factor is omitted. Bayes' rule with the same integrand gives the law of \(\log\sigma_{t-1}\) given these two observations.

\paragraph{Stage 2: propagation.}
We carry each value of \(\log\sigma_{t-1}\) under this updated law through~\eqref{eq:filter-step} without the orthogonal shock. We then match the mean and the variance of the result and add \(\varepsilon^2\Delta t\) for the orthogonal shock. This gives the predicted law \(N(\tilde\mu_t,\tilde\varsigma_t^2)\) of \(\log\sigma_t\), with expectations \(\tilde\E_t\).

\paragraph{Stage 3: the index.}
The index close \(I_t\), in decimal units, depends on \(\sigma_t\) through \(\log I_t=\log F(\sigma_t)+e_t\), where \(F=F^{Q_h}_{30/365}\) is the map~\eqref{eq:index-map} and \(e_t\) is Gaussian with scale \(s_V\). We write \(Q_h\) for the pricing measure of this map, which the filter estimates from the history, and we mark its quantities by the subscript \(h\). Under~\(Q_h\) the volatility drift keeps \(A\) and \(B\) and has the quadratic coefficient \(C_{Q,h}\), as under the proportional risk prices of~\eqref{eq:pq-map}. With \(\log\hat I_t=\tilde\E_t[\log F(\sigma_t)]\) and \(\Omega_t=s_V^2+\widetilde{\operatorname{Var}}_t[\log F(\sigma_t)]\), the index contributes the predictive density
\begin{equation}
 f_t^{(2)}=N\bigl(\log I_t;\,\log\hat I_t,\,\Omega_t\bigr).
 \label{eq:filter-index-density}
\end{equation}
We update the mean and the variance of \(\log\sigma_t\) by the Gaussian rule. Its gain is \(\widetilde{\operatorname{Cov}}_t[\log\sigma_t,\log F(\sigma_t)]/\Omega_t\), with the moments from the same quadrature, and the result is \(N(\hat\mu_t,\hat\varsigma_t^2)\).

For each trial parameter vector we compute \(F\) once. We solve the backward equation for the expected integrated variance in the coordinate \(\log\sigma\), on 301 points between \(\log0.004\) and \(\log5\), with 48 Crank--Nicolson steps and exponentially fitted differences. Between the points we interpolate \(\log F\) linearly in \(\log\sigma\).

\paragraph{Objective.}
The parameter vector \(\Theta_h\) collects \(\theta\), \(\kappa_1\), \(\kappa_2\), \(\beta\), \(\varepsilon\), \(C_{Q,h}\), \(a_R\), \(s_R\) and \(s_V\), with \(A=\kappa_1\theta\), \(B=\kappa_2\theta-\kappa_1\) and \(C_P=\kappa_2\). We search over \(C_{Q,h}=\max(\beta,0)+m_C\) with \(m_C\geq0\), as in the calibration rule after Corollary~\ref{cor:pq}, which keeps the model inside the domain of Proposition~\ref{prop:martingale}. The quasi-log-likelihood is the average over the \(n_h\) scored sessions, from session 22 through the preceding close,
\begin{equation}
 \mathcal H(\Theta_h)=\frac1{n_h}\sum_{t=22}^{21+n_h}\bigl(\log f_t^{(1)}+\log f_t^{(2)}\bigr).
 \label{eq:filter-objective}
\end{equation}
We maximise \(\mathcal H\) by L-BFGS-B within box bounds from two fixed starting points and keep the converged run with the larger value. The likelihood is approximate in four places: the Gaussian law of the state, the Euler step with the variance at the start of the session, the Gaussian logarithmic errors and the independence of \(u_t\) from the return shock. Its maximiser is therefore a quasi-maximum-likelihood estimate. On all nine SPX dates the estimated \(\beta\) is negative and \(m_C\) reaches its lower bound of zero. Thus \(C_{Q,h}=0\) in each fit with the SPY realised-variance proxy. The estimated index map lies on the boundary of the admissible family. At \(C_{Q,h}=0\) the stationary law of volatility under \(Q_h\) is inverse-Gamma with shape \(1-2B/v^2\) (Proposition~\ref{prop:stationary}). The shape lies between 2.4 and 2.5 on the nine SPX dates, so the stationary variance has a finite mean and an infinite second moment. We impose the fourth property of robustness on the option calibrations of Section~\ref{sec:evidence-fits} and not on the index map.

The sum in~\eqref{eq:filter-objective} starts at session 22. The filter starts from the long-run level of the trial parameters, so the first predictive densities measure how far the volatility at the start of the sample lies from that level. The first 21 observations therefore only update the filter. They are 21 daily observations on the 365-day clock of BTC and 21 sessions on the 252-session clock of the other assets. The warm-up matters where a sample starts in a volatile period. The GLD sample starts on 2 January 2009 with GVZ at 41.86\%, and without the warm-up the Heston level \(\sqrt{\theta}\) for the GLD example is 27.1\%, against 17.9\% with it. For the 3/2 model, whose level \(\sqrt{a/c}\) is infinite at \(c=0\), the filter starts from the median of the index over the sample. After the warm-up this choice leaves the scored likelihood unchanged to numerical precision.

\begin{table}[htbp]\centering\small
\caption{Every specification gives a strongly negative historical return--volatility correlation for SPX and one close to zero for gold and Treasuries. Physical parameters of the seven specifications in the notation of Section~\ref{sec:diffusions}, estimated by the filter quasi-likelihood of this appendix on the sample of each example, which ends at the close before the surface date: 22 September 2003 to 14 July 2026 (SPXW), 2 January 2009 to 27 March 2024 (GLD), 22 April 2015 to 1 August 2024 (TLT) and 25 March 2021 to 3 March 2024 (BTC). The first 21 observations of each sample only update the filter, so the scores start on 21 October 2003, 3 February 2009, 21 May 2015 and 15 April 2021. For SPXW the 3/2 coefficient \(c\) is at the shape floor \(2+2c/\nu^2=2.01\). Speeds \(\kappa\), \(\kappa_1\), \(\kappa_2\) and \(a\) are annual. The level \(\theta\) is a variance for Heston and the GARCH diffusion and a volatility otherwise, and \(m\) is the mean of \(\log\sigma\). Sources: Bloomberg, the Chicago Booth Risk Lab and Deribit.}\label{tab:filter-estimates}
\vspace{4pt}
\setlength{\tabcolsep}{2pt}
\begin{tabular}{@{}llrrrr@{\hspace{10pt}}llrrrr@{}}\toprule
Specification &  & SPXW & GLD & TLT & BTC & Specification &  & SPXW & GLD & TLT & BTC\\\midrule
Heston & $\theta$ & 0.042 & 0.032 & 0.037 & 0.450 & Quadratic LogSV & $\theta$ & 0.178 & 0.159 & 0.151 & 0.615 \\
 & $\kappa$ & 3.52 & 2.82 & 1.19 & 3.99 &  & $\kappa_1$ & 4.20 & 1.22 & 0.50 & 2.99 \\
 & $\nu$ & 0.50 & 0.26 & 0.24 & 1.23 &  & $\kappa_2$ & 15.09 & 20.98 & 16.14 & 4.51 \\
 & $\rho$ & $-0.855$ & 0.013 & $-0.022$ & $-0.207$ &  & $\beta$ & $-1.214$ & 0.012 & 0.002 & $-0.179$ \\
 &  &  &  &  &  &  & $\varepsilon$ & 0.795 & 0.760 & 0.786 & 0.984 \\
Signed Gaussian & $\theta$ & 0.161 & 0.155 & 0.136 & 0.586 &  &  &  &  &  &  \\
 & $\kappa$ & 2.73 & 2.53 & 1.30 & 3.28 & GARCH diffusion & $\theta$ & 0.029 & 0.032 & 0.026 & 0.514 \\
 & $\nu$ & 0.226 & 0.118 & 0.116 & 0.550 &  & $\kappa$ & 4.57 & 2.17 & 1.25 & 2.31 \\
 & $\rho$ & $-0.848$ & 0.007 & $-0.018$ & $-0.219$ &  & $\nu$ & 3.02 & 1.60 & 1.58 & 2.03 \\
 &  &  &  &  &  &  & $\rho$ & $-0.854$ & 0.031 & 0.007 & $-0.176$ \\
Exponential OU & $m$ & $-2.01$ & $-1.99$ & $-2.01$ & $-0.59$ &  &  &  &  &  &  \\
 & $\kappa$ & 4.02 & 1.54 & 1.37 & 3.83 & 3/2 & $a$ & 5.50 & 6.23 & 4.82 & 9.39 \\
 & $\nu$ & 1.35 & 0.76 & 0.80 & 1.02 &  & $c$ & 1.10 & 184.48 & 137.78 & 15.01 \\
 & $\rho$ & $-0.834$ & 0.016 & 0.005 & $-0.182$ &  & $\nu$ & 14.80 & 9.49 & 10.99 & 3.72 \\
 &  &  &  &  &  &  & $\rho$ & $-0.857$ & 0.034 & 0.012 & $-0.135$ \\
Linear LogSV & $\theta$ & 0.146 & 0.154 & 0.159 & 0.596 &  &  &  &  &  &  \\
 & $\kappa$ & 5.45 & 2.82 & 1.44 & 3.48 &  &  &  &  &  &  \\
 & $\beta$ & $-1.162$ & 0.019 & 0.005 & $-0.176$ &  &  &  &  &  &  \\
 & $\varepsilon$ & 0.783 & 0.801 & 0.802 & 0.994 &  &  &  &  &  &  \\
\bottomrule\end{tabular}
\end{table}

\begin{figure}[htbp]\centering
\includegraphics[width=0.9\textwidth]{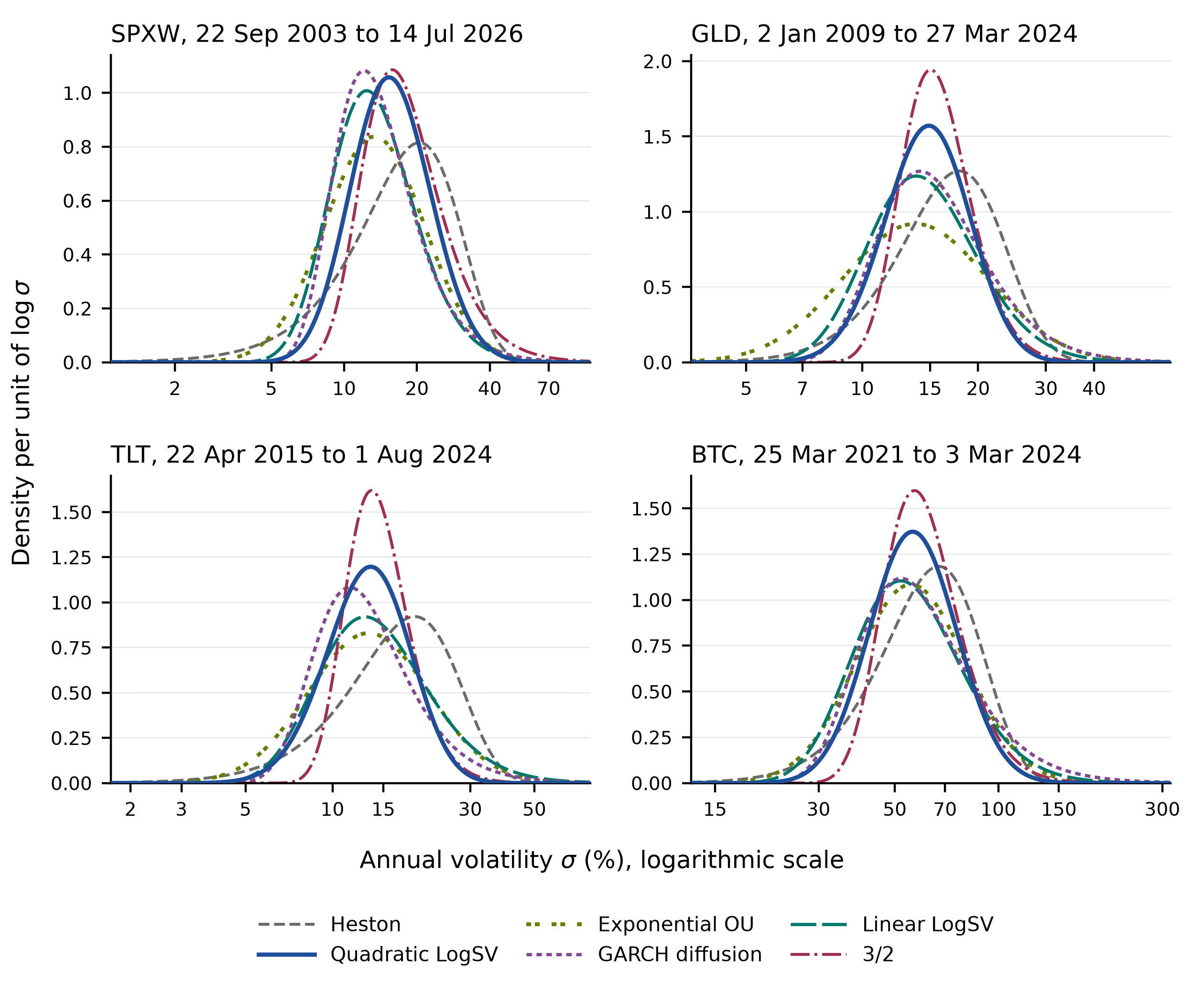}
\caption{Quadratic LogSV gives a nearly symmetric stationary law of log volatility, Heston a long left tail and the inverse-Gamma specifications a long right tail. Stationary densities of \(\log\sigma\) under \(P\) at the historical estimates of Table~\ref{tab:filter-estimates}, for the estimation samples in the panel titles. Signed Gaussian volatility is omitted because its state takes both signs. Sources: Bloomberg, the Chicago Booth Risk Lab and Deribit.}\label{fig:stationary}\end{figure}

\paragraph{Estimates for the seven specifications.}

The filter runs in the coordinate of each specification in Table~\ref{tab:method-coefficients}, which is \(V\) for Heston, \(Y\) for signed Gaussian volatility, \(\log\sigma\) for exponential OU and the two LogSV specifications, and \(\log V\) for the GARCH diffusion and the 3/2 model. Its Euler step uses the drift and the diffusion of that coordinate under \(P\), and the asset volatility \(g\) replaces \(\sigma\) in the common shock and in the measurement equations. For Heston and signed Gaussian volatility we floor \(|g|\) at \(10^{-6}\) in the return density and the common shock. Each specification maps its state to the index with one pricing coefficient that differs from its physical value. This coefficient is \(\kappa\) at an unchanged \(\kappa\theta\) for Heston, signed Gaussian volatility, linear LogSV and the GARCH diffusion, \(m\) for exponential OU, \(C\) for quadratic LogSV and \(c\) for the 3/2 model. The change is a proportional kernel for Heston, signed Gaussian volatility, quadratic LogSV and the 3/2 model, and a deterministic kernel for the other three. Table~\ref{tab:filter-estimates} reports the physical parameters at the four example dates of Section~\ref{sec:evidence-fits}. Under every specification the return--volatility correlation, \(\rho\) or \(\beta/v\), lies between \(-0.86\) and \(-0.83\) for SPX and within 0.04 of zero for GLD and TLT. The boundary result for quadratic LogSV extends to the other specifications. Over the \histFits{} historical fits behind the calibrations of Section~\ref{sec:evidence-fits}, the pricing coefficient of the index map is at the lower end of its admissible range in \histIndexBinds{} (the coefficient of exponential OU is unbounded). The moment bound of the GARCH diffusion binds in \garchHistMomentBinds{} of its \panelSurfaces{} historical fits.

The shape floor of the 3/2 model (Section~\ref{sec:evidence-fits}) binds in the physical drift and in the index map on all nine SPX dates. Without the floor the maximum of the quasi-likelihood lies at \(c=0\), where the stationary second moment of the variance is infinite.

Figure~\ref{fig:stationary} shows the stationary laws of \(\log\sigma\) under \(P\) at the estimates of Table~\ref{tab:filter-estimates}. The GIG law of quadratic LogSV has double-exponential tails in \(\log\sigma\) on both sides, and at these estimates it is nearly symmetric. The Gamma law of the Heston variance has an exponential left tail, and the inverse-Gamma laws of linear LogSV, the GARCH diffusion and the 3/2 model have an exponential right tail. For SPXW the 99.9\% quantile of \(\sigma\) is 50.6\% under quadratic LogSV, against 80.2\% under the GARCH diffusion at its moment bound and 104.1\% under the 3/2 model at the shape floor, and the 0.1\% quantile under Heston is 1.1\%.

\FloatBarrier

\section{Conditional Monte Carlo for the seven specifications}
\label{app:mc}

\subsection{The conditional formula}

In~\eqref{eq:method-sde} the coordinate is driven by the Brownian motion \(W^{y}=\rho W^{(0)}+\sqrt{1-\rho^2}\,W^{(1)}\). We write the return noise as \(W^{(0)}=\rho W^{y}+\sqrt{1-\rho^2}\,W^{\perp}\), where \(W^{\perp}=\sqrt{1-\rho^2}\,W^{(0)}-\rho W^{(1)}\) is independent of \(W^{y}\). The path of \(y\) depends on \(W^{y}\) alone. Conditional on this path,
\begin{equation}
 X_T-X=\rho\mathcal J_T-\tfrac12\mathcal I_T+\sqrt{1-\rho^2}\int_0^Tg(y_t)\dd W_t^{\perp},\qquad
 \mathcal I_T=\int_0^Tg(y_t)^2\dd t,\qquad \mathcal J_T=\int_0^Tg(y_t)\dd W_t^{y}.
 \label{eq:mc-decomposition}
\end{equation}
Given the path, the last integral has a deterministic integrand, so it is Gaussian with mean zero and variance \((1-\rho^2)\mathcal I_T\). Hence \(X_T-X=\mathcal M+\Sigma Z\), with \(Z\) standard normal and independent of the path, and
\begin{equation}
 \mathcal M=\rho\mathcal J_T-\tfrac12\mathcal I_T,\qquad \Sigma^2=(1-\rho^2)\,\mathcal I_T .
 \label{eq:mc-conditional}
\end{equation}
This is the conditioning of \citet{Willard1997} and \citet{RomanoTouzi1997}. \citet{LiptonSepp2022} state it for a general one-factor variance process and use it as the outer loop of a solver for barrier options. The derivation needs only one Brownian motion driving the coordinate and a constant \(\rho\). It therefore covers all seven specifications, including signed Gaussian volatility, where \(g\) enters \(\mathcal J_T\) with its sign.

The factor \(e^{\mathcal M+\Sigma^2/2}=e^{\rho\mathcal J_T-\rho^2\mathcal I_T/2}\) has expectation \(\E^Q[e^{X_T-X}]\), which equals one if and only if the discounted asset is a true martingale. With \(e^{-X^{*}}=e^{-\bar\mu(T)}K/S_0\), the conditional expectation of the capped payoff in~\eqref{eq:method-price}, in forward units, is
\begin{equation}
 \Pi=e^{\mathcal M+\Sigma^2/2}\mathcal{N}(-d_1)+e^{-X^{*}}\mathcal{N}(d_2),
  \qquad d_2=\frac{\mathcal M+X^{*}}{\Sigma},\qquad d_1=d_2+\Sigma ,
 \label{eq:mc-capped}
\end{equation}
for \(\Sigma>0\), where \(\mathcal{N}\) is the standard normal distribution function. At \(\Sigma=0\) the payoff is \(\min\{e^{\mathcal M},e^{-X^{*}}\}\). We average \(\Pi\) over the paths and recover calls and puts as in Section~\ref{sec:method}. The simulation and~\eqref{eq:method-price} therefore value the same capped payoff. In forward units, the conditional call of \citet[eq.~(23) of the magazine version]{LiptonSepp2022} equals \(e^{\mathcal M+\Sigma^2/2}-\Pi\), with the random factor in place of its mean.

\subsection{Discretisation}
We simulate the shocks driving the volatility state in~\eqref{eq:method-sde} and integrate out the independent Gaussian component of the return in closed form. We average over 32,768 antithetic pairs. Each interval of length \(\Delta\) years between successive observation dates, starting at valuation, has \(8(\lfloor360\Delta\rfloor+1)\) time steps. The standard error (SE) uses the independent pair averages and measures sampling uncertainty only.

The steps of an interval have equal length \(\Delta t\). On step \(k\), let \(z_k\) be the standard normal shock of the coordinate, independent of the path up to \(t_k\). Let \(g_k\) be the asset volatility at \(t_k\) and \(\Delta\mathcal I_k=\tfrac12\Delta t\,(g_k^2+g_{k+1}^2)\) the trapezoidal variance of the step. For six specifications we accumulate
\begin{equation}
 \mathcal M=\sum_k\Bigl(\tilde\rho\,g_k\sqrt{\Delta t}\,z_k-\tfrac12\tilde\rho^{\,2}g_k^2\Delta t-\tfrac12\Sigma_k^2\Bigr),\qquad
 \Sigma^2=\sum_k\Sigma_k^2,\qquad \Sigma_k^2=(1-\tilde\rho^{\,2})\,\Delta\mathcal I_k,
 \label{eq:mc-sums}
\end{equation}
with \(\tilde\rho=\rho\) except for the two Ornstein--Uhlenbeck specifications. The leverage term uses \(g_k\), which is known before \(z_k\) is drawn. Each step therefore contributes a factor \(e^{\tilde\rho g_k\sqrt{\Delta t}\,z_k-\tilde\rho^{\,2}g_k^2\Delta t/2}\) with conditional mean one, and the discretised forward has mean one for any parameters. The scheme cannot reproduce a loss of martingality. This limitation does not affect the comparison of Section~\ref{sec:mc-validation}, because every calibration satisfies the conditions of Table~\ref{tab:scorecard}. The six specifications differ only in the step of their state, and Heston uses a different construction.

\paragraph{Signed Gaussian and exponential OU volatility.}
The state \(\xi\) is \(Y\) or \(\log\sigma\), an Ornstein--Uhlenbeck process with speed \(\kappa\), centre \(\bar\xi\) equal to \(\theta\) or \(m\), and noise \(\nu\). We use the exact transition
\begin{equation}
 \xi_{k+1}=\xi_k+\bigl(1-e^{-\kappa\Delta t}\bigr)(\bar\xi-\xi_k)+\nu\sqrt{\frac{1-e^{-2\kappa\Delta t}}{2\kappa}}\,z_k,
 \label{eq:mc-ou-step}
\end{equation}
with \(g=\xi\) for signed Gaussian volatility and \(g=e^{\xi}\) for exponential OU. The exact step is where the sums~\eqref{eq:mc-sums} need an adjustment. The shock \(z_k\) is the normalised integral of \(e^{-\kappa(t_{k+1}-s)}\) against \(W^{y}\) over the step. This integral differs from the normalised Brownian increment. Its correlation with \((W^{y}_{t_{k+1}}-W^{y}_{t_k})/\sqrt{\Delta t}\) is \(\sqrt{2\tanh(\kappa\Delta t/2)/(\kappa\Delta t)}\). We condition on \(z_k\) alone, so the part of the Brownian increment orthogonal to \(z_k\) moves into the residual. Hence \(\tilde\rho=\rho\sqrt{2\tanh(\kappa\Delta t/2)/(\kappa\Delta t)}\) in~\eqref{eq:mc-sums}, which tends to \(\rho\) as \(\Delta t\to0\).

\paragraph{Linear LogSV, quadratic LogSV and the GARCH diffusion.}
The state \(\mathcal X\), which is \(\sigma\) for the two LogSV specifications and \(V\) for the GARCH diffusion, solves \(\dd\mathcal X_t=(A+B\mathcal X_t-C\mathcal X_t^2)\dd t+v_{\mathcal X}\mathcal X_t\dd W_t^{y}\). In the notation of~\eqref{eq:quad-vol}, quadratic LogSV has \(A=\kappa_1\theta\), \(B=\kappa_2\theta-\kappa_1\), \(C=\kappa_2\) and \(v_{\mathcal X}=v\). Linear LogSV has \(A=\kappa\theta\), \(B=-\kappa\), \(C=0\) and \(v_{\mathcal X}=v\), and the GARCH diffusion has the same \(A\), \(B\) and \(C\) with \(v_{\mathcal X}=\nu\). In \(\xi=\log\mathcal X\) we take the two exponential terms of the drift at the end of the step:
\begin{equation}
 \xi_{k+1}-\Delta t\,Ae^{-\xi_{k+1}}+\Delta t\,Ce^{\xi_{k+1}}=\xi_k+\Delta t\bigl(B-\tfrac12v_{\mathcal X}^2\bigr)+v_{\mathcal X}\sqrt{\Delta t}\,z_k .
 \label{eq:mc-log-step}
\end{equation}
The left side increases strictly in \(\xi_{k+1}\), so the equation has one root, which we find by Newton iteration inside a bracket. The implicit terms prevent the overshoot that an explicit step produces at very low or very high levels. Then \(g=\mathcal X\) for the two LogSV specifications and \(g=\sqrt{\mathcal X}\) for the GARCH diffusion, and \(\tilde\rho=\rho\), with \(\rho=\beta/v\) for LogSV.

\paragraph{The 3/2 model.}
We simulate \(\xi=V^{-1/2}\), which solves
\begin{equation}
 \dd \xi_t=\Bigl(\frac{4c+3\nu^2}{8\xi_t}-\frac{a}{2}\,\xi_t\Bigr)\dd t-\frac{\nu}{2}\dd W_t^{y}.
 \label{eq:mc-threehalves-sde}
\end{equation}
The drift-implicit step
\begin{equation}
 \bigl(1+\tfrac12a\Delta t\bigr)\xi_{k+1}-\frac{(4c+3\nu^2)\Delta t}{8\xi_{k+1}}=\xi_k-\tfrac12\nu\sqrt{\Delta t}\,z_k
 \label{eq:mc-threehalves-step}
\end{equation}
is a quadratic equation in \(\xi_{k+1}\) with exactly one positive root, and \(g=1/\xi\). The noise of \(\xi\) has the sign opposite to that of \(V\), while the return keeps its orientation, so \(\tilde\rho=\rho\).

\paragraph{Heston.}
We use the quadratic-exponential scheme of \citet{Andersen2008} with his martingale correction. Given \(V_k\), the scheme draws \(V_{k+1}\) either as a squared shifted Gaussian or from a mixture of an atom at zero and an exponential law, matching the conditional mean and variance of the Cox--Ingersoll--Ross transition. It switches between the two where the conditional variance over the squared conditional mean reaches 3/2. The square-root dynamics give \(\rho\mathcal J_T=(\rho/\nu)(V_T-V_0-\kappa\theta T+\kappa\mathcal I_T)\), the substitution of \citet{LiptonSepp2022}, so no stochastic integral is summed. With the trapezoidal \(\Delta\mathcal I_k\), the coefficient of \(V_{k+1}\) in the contribution of step \(k\) to \(\mathcal M+\Sigma^2/2\) is \(\varpi=(\rho/\nu)(1+\tfrac12\kappa\Delta t)-\tfrac14\rho^2\Delta t\). Following Andersen, we replace the remaining terms by a logarithmic moment:
\begin{equation}
 \mathcal M_k=\varpi\bigl(V_{k+1}-\E_kV_{k+1}\bigr)-\log\E_k\bigl[e^{\varpi(V_{k+1}-\E_kV_{k+1})}\bigr]-\tfrac12\Sigma_k^2,\qquad
 \Sigma_k^2=(1-\rho^2)\,\Delta\mathcal I_k,
 \label{eq:mc-heston-step}
\end{equation}
where \(\E_k\) is the expectation under the discretised transition given \(V_k\), and \(\mathcal M\) and \(\Sigma^2\) are the sums of \(\mathcal M_k\) and \(\Sigma_k^2\). The moment has a closed form under both branches, so each step again contributes a factor with conditional mean one. The implementation stops if the moment is infinite.

\FloatBarrier

\section*{Use of Generative-AI tools declaration}

The authors used Claude (Anthropic) and Codex (OpenAI) to design and check the code that produces the tables and figures, to draft and proofread parts of the text, and to check references. The authors reviewed, edited, and verified all such content and take full responsibility for the content of the article.

\end{document}